\documentclass{article}

\usepackage{fullpage}

\usepackage{enumitem}
\usepackage{graphicx}
\usepackage{color}
\usepackage{amsmath}
\usepackage{amsfonts}
\usepackage{amssymb}
\usepackage{amscd}
\usepackage{amsthm}
\usepackage{bbm}
\usepackage{hyperref}

\usepackage{tikz-cd}
\usetikzlibrary{decorations.markings}

\tikzstyle{mid}=[decoration={markings, mark=at position 0.55 with {\arrow{>}}}, postaction={decorate}]

\usepackage{mathtools}
\usepackage{mathrsfs}

\numberwithin{equation}{section}

\newtheorem{thm}{Theorem}[section]
\newtheorem{lem}[thm]{Lemma}
\newtheorem{prop}[thm]{Proposition}
\newtheorem{cor}[thm]{Corollary}
\newtheorem{assum}[thm]{Assumption}
\newtheorem{defn}[thm]{Definition}

\newcommand{\caA}{{\mathcal A}}
\newcommand{\caB}{{\mathcal B}}

\newcommand{\caH}{{\mathcal H}}
\newcommand{\caI}{{\mathcal I}}

\newcommand{\caO}{{\mathcal O}}

\newcommand{\bbC}{{\mathbb C}}

\newcommand{\bbN}{{\mathbb N}}

\newcommand{\bbR}{{\mathbb R}}

\newcommand{\ad}{\mathrm{ad}}
\newcommand{\diam}{\operatorname{diam}}
\newcommand{\dist}{\mathrm{dist}}

\newcommand{\norm}[1]{\left\Vert #1\right\Vert}
\newcommand{\ep}[1]{\mathrm{e}^{#1}}
\newcommand{\iu}{\mathrm{i}}

\newcommand{\CLR}{C_{\mathrm{LR}}}
\newcommand{\muLR}{\mu_{\mathrm{LR}}}

\title{Stretched-exponentially sharp local counterdiabatic driving}
\author{Sven Bachmann$^1$, Marcel Maier$^2$, Amanda Young$^3$}
\date{{\small $^1$Department of Mathematics, The University of British Columbia, Vancouver, BC V6T 1Z2, Canada\\
$^2$\href{https://www.linkedin.com/in/marcel-oliver-maier}{\includegraphics{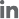}} Mathematisches Institut der Universit\"at M\"unchen, Theresienstr. 39, D-80333 M\"unchen, Germany \\
$^3$Department of Mathematics, University of Illinois Urbana-Champaign, Urbana, IL 61801, USA\\} \bigskip \today}

\begin{document}

\maketitle

\begin{abstract}
   In a fully interacting many-body setting, we prove that a slowly driven system remains stretched-exponentially close to an appropriately dressed ground state, provided the Hamiltonian is uniformly gapped and depends analytically on the parameter. The local superadiabatic dressing is built in a recursive manner and the stretched-exponential decay is obtained by an optimal truncation strategy. 
\end{abstract}

\section{Introduction}\label{sec:intro}

The goal of the `shortcuts to adiabaticity' program is to prepare the final state of an adiabatic process without the long times required by the adiabatic theorem. One of its main tools is counterdiabatic driving~\cite{DemirplakRice,Berry} (see also~\cite{GueryOdelin} for a review) where an auxiliary term $H_{\mathrm{cd}}(t)$ is added to the Hamiltonian $H_t$ so that the dynamics follows the instantaneous ground state exactly at any speed. Concretely, if $P_t$ is the gapped ground state projection of $H_t$, one requires that
\begin{equation*}
    \iu \partial_t P_t = [H_t + H_{\rm{cd}}(t),P_t].
\end{equation*}
As first exemplified by Kato~\cite{Kato}, this can always be obtained with the choice
\begin{equation*}
    H_{\rm{Kato}}(t) = \iu [\partial_t P_t,P_t].
\end{equation*}
In rescaled time $s = \epsilon t$ with $\epsilon\ll1$ and $s\in[0,1]$, this becomes
\begin{equation*}
    \iu\epsilon \dot P_s = [H_s + \epsilon H_{\rm{Kato}}(s),P_s],
\end{equation*}
so the counterdiabatic term is proportional to the speed of the driving. 

In this paper we are concerned with the slow regime $\epsilon\ll1$, and with the question of how small a local counterdiabatic term can be made. The idea is to replace $P_s$ by a dressed projection
\begin{equation*}
    \Pi_\epsilon(s) = U_\epsilon(s) \, P_s \, U_\epsilon(s)^*,
\end{equation*}
which remains at most $\caO(\epsilon)$ away from $P_s$ at all times, and which is exactly transported by the flow of $H_s + R(s)$ where $R(s)$ is a counterdiabatic term of higher order in $\epsilon$. An iterative superadiabatic construction was first introduced in~\cite{Garrido,BerryQPC}. This can be pushed to an exponentially small bound, provided the driving is analytic~\cite{JoyePfister, Nenciu1993, HagedornJoye}. 

In the many-body setting, a direct application of the above ideas fails: A brief analysis of the general adiabatic bounds reveals that the constants involved diverge with the number of particles, or the volume (at finite density), making the estimates meaningless in the physically relevant regime of first taking the thermodynamic limit, $\epsilon\ll1$ second. Another appearance of this is that $H_{\mathrm{Kato}}$ is in general not only extensive, but is also nonlocal because it involves a spectral projection and its derivative. That the adiabatic principle can be proved to hold nonetheless requires a careful analysis that takes locality into account. 

To lowest order, Kato's counterdiabatic term must be replaced by its local version, the so-called quasiadiabatic generator, $K_s$, originally proposed by Hastings~\cite{HastingsLSM,HastingsWen}, and analyzed in~\cite{BMNS, NSY}. Combining this with a superadiabatic expansion, quasi-local tools yield an adiabatic theorem~\cite{BDF} for sufficiently smooth Hamiltonians, see also~\cite{MonacoTeufel}. This also motivated the search for appropriate local counterdiabatic terms~\cite{SP,Claeys}. The first-order counterdiabatic term $\epsilon K_s$ does not by itself yield a useful bound. This is ultimately due to the fact that a Lieb-Robinson bound costs $\caO(\epsilon^{-d})$ over adiabatic times of order $\epsilon^{-1}$, where $d$ is the spatial dimension. The local superadiabatic dressing must therefore be carried out to an order proportional to $d$ to yield a small error $\epsilon\ll1$.

If the Hamiltonian is smooth, the construction of~\cite{BDF} can be carried to all orders, and so the counterdiabatic term is $\caO(\epsilon^{\infty})$. Importantly, locality deteriorates with increasing order and it remained unclear if the results could be extended beyond an order-by-order superadiabatic construction. If the driving is analytic, \cite{BDFPRL} provides a heuristic argument that the superadiabatic expansion can be optimally truncated, with a stretched-exponential error~$\caO(\ep{-c/\epsilon^{1/d}})$.

In this paper, we confirm that prediction and construct a stretched-exponentially small counterdiabatic term. Specifically, we prove that for any local observable $O$ supported in a finite set $X$, 
\begin{equation*}
    \left\vert \langle \psi_\epsilon(s), O \psi_\epsilon(s)\rangle - \langle \varphi_\epsilon(s), O \varphi_\epsilon(s)\rangle \right\vert 
    \leq C \vert X\vert^2 \norm{O} \ep{-c/\epsilon^\xi},\quad \text{for any }\xi < \frac{1}{9d+3}.
\end{equation*}
Here $\varphi_\epsilon(s)$ is in the range of  the dressed ground state projection $\Pi_\epsilon(s)$ and $\psi_\epsilon(s)$ is the Schr\"odinger evolved state with initial condition $\psi_\epsilon(0)\in\operatorname{Ran}( \Pi_\epsilon(0))$. We do not claim that $9d +3$ is sharp, but we recover the linear scaling in the spatial dimension proposed in~\cite{BDFPRL}.

The stretched-exponential bound is obtained following the optimal truncation argument of~\cite{HagedornJoye}. This requires a careful control of the recursive construction of~\cite{BDF}, which was initiated in~\cite[Part III]{Thesis}. A naive analysis of the estimates of~\cite{BDF} yields a bound of the form $n^{c n^2}(C\epsilon)^n$ after the $n$th step of the recursion. For an optimal truncation argument to go through, one needs instead a bound of the form $n^{c n}(C\epsilon)^n$ --- it suffices to pick $n = (2C\epsilon)^{-\frac{1}{c}}$. The key ingredient to overcome this barrier is a local complexification of the dynamics: By a simple combination of the maximum principle and Cauchy's estimate for derivatives of holomorphic functions, this allows for an efficient control not only of the dynamics, but also of its derivatives. This bypasses a repeated use of Duhamel's formula and the Lieb-Robinson bound and yields the necessary improvement.

Our theorem belongs to a broader family of results on exponentially slow processes in local many-body systems. Closest to the present construction is~\cite{TeufelNEASS}, where the time-dependent dressing transformation is applied in cases where the perturbation is allowed to close the spectral gap. In that case, the dressed ground state projection is no longer close to an actual gapped ground state, but it is a non-equilibrium almost stationary state. The construction is to all orders, but with no precise control of the constants' dependence on the order.

In the moving frame of the quasiadiabatic flow $V(s)$, where $V(s)$ is the propagator generated by $K_s$, the slowly driven system becomes a gapped Hamiltonian $\tilde H_s = V(s)^* H_s V(s)$ perturbed by a local term $\epsilon\tilde K_s = \epsilon V(s)^* K_s V(s)$. This is the time-dependent version of~\cite{YinLucas}, which proves that static local perturbations of gapped Hamiltonians can be block-diagonalized up to a stretched-exponentially small remainder. There, the superadiabatic dressing reduces to a Schrieffer-Wolff transformation~\cite{SchriefferWolff}, see also~\cite{BravyiSF} and the earlier~\cite{DattaSF} for many-body applications. This follows earlier works on prethermalization~\cite{ADH,Kuwahara,ADHH}. The new feature here is the time dependence. Every $s$-dependent dressing produces a term containing the derivative of the previous coefficient, and bounding it requires $s$-derivatives of the inverse Liouvillean. As briefly mentioned above, this is where analyticity in $s$ enters crucially. Note that in the special case where the unperturbed Hamiltonian is commuting and has integer spectrum, the time scale is in fact exponential~\cite{ADHH,Gallone}, and we believe that a similar improvement could be obtained in that case for slow, weak driving as well.

The exponentially slow heating of periodically driven systems at high frequency rests on a dual mechanism. In linear response~\cite{ADH}, the energy to be absorbed is large, and the smallness comes from the analyticity in time of the system's own local dynamics, in a strip whose width does not depend on the volume; see~\cite{Kuwahara, ADHH} for corresponding statements beyond linear response. In the adiabatic problem the energy needed to leave the spectral subspace is the gap $\gamma$, and the smallness comes from the analyticity of the drive. Our proof combines the two, since it continues the system's dynamics in the drive parameter. Light-cone propagation makes the available strip shrink, which turns the one-body exponential of~\cite{HagedornJoye} into a stretched exponential. Finally, we point out that quasi-periodic driving~\cite{Else,GL} also leads to stretched exponentials.

We start by setting up the adiabatic problem, recalling the iterative construction of~\cite{BDF} in Section~\ref{sec:setup}. We then focus on the central new element of this paper  in Section~\ref{sec:analyticity}, which is the local analytic extension of the dynamics and of the inverse Liouvillean. This yields the central technical estimate, which we summarize in Propositions~\ref{prop:Iderivs} and~\ref{prop:MainTech}. Section~\ref{sec:proof} gathers those estimates to prove the main adiabatic theorem. Finally, we defer the proofs of some technical lemmas to Section~\ref{sec:garage}.

\section{The iterative construction}\label{sec:setup}

\subsection{Setup and the main result}

We consider a countable graph $\Gamma$ with graph metric $d(\cdot,\cdot)$, which we refer to as the lattice. It is $d$-dimensional in the sense that
\begin{equation}\label{eq: dim d}
    \sup_x|B_r(x)|\le c_\Gamma(1+r)^d
\end{equation}
for all $r\ge0$. A finite volume $\Lambda\subset\Gamma$ carries the Hilbert space $\caH_\Lambda = \bigotimes_{x\in\Lambda}\caH_x$, where each $\caH_x$ is finite-dimensional. For any finite set $X\subset\Gamma$, $\caA_X = \caB(\caH_X)$ is the algebra of observables, and recall that there is a natural norm-preserving embedding of $\caA_X$ into $\caA_Y$ whenever $X\subset Y$. The local Hamiltonian associated to $\Lambda$ corresponding to a time-dependent interaction $\Phi_s$ is $H_s=\sum_{X\subset\Lambda}\Phi_s(X)$, and the dynamics in slow time $s\in[0,1]$ is
\begin{equation}\label{eq:Schroedinger}
  \iu \epsilon  \dot\psi_\epsilon(s) = H_s\psi_\epsilon(s).   
\end{equation}
The corresponding unitary propagator is the solution of
\begin{equation*}
  \iu\epsilon  \dot U_{\epsilon}(s,r) = H_sU_{\epsilon}(s,r), \qquad U_{\epsilon}(r,r) = \mathbbm{1}.
\end{equation*}
In this work, we consider a fixed, but arbitrary, finite volume $\Lambda$. All estimates below are uniform in $\Lambda$, and they do not depend on the dimensions of the $\caH_x$. Moreover, we consider a fixed time-dependent interaction $\Phi_s$ that satisfies the following analytical and decay assumptions.

\begin{assum}\label{ass:A} The interaction $\Phi$ satisfies the following two properties.
\begin{enumerate}[label=(\roman*)]
\item There is $\rho>0$ such that for each finite set $X\subset \Gamma$, $z\mapsto\Phi_z(X)\in\caA_X$ is analytic in the complex neighbourhood
\begin{equation*}
    S_\rho=\{z\in\bbC:\dist(z,[0,1])<\rho\}
\end{equation*}
and self-adjoint for real $z$.
\item There is $\mu_*>0$ such that
\begin{equation*}
     J^{(1)}_{\Phi} = \sup_{x\in\Gamma}\sum_{X\ni x}\vert X\vert \, \ep{\mu_*\diam(X)}\sup_{z\in S_\rho}\norm{\Phi_z(X)}<\infty .
\end{equation*}
\end{enumerate}
\end{assum}
\noindent Note that (ii) immediately implies that
\begin{equation*}
     J_\Phi=\sup_{x\in\Gamma}\sum_{X\ni x}\ep{\mu_*\diam(X)}\sup_{z\in S_\rho}\norm{\Phi_z(X)}<\infty .
\end{equation*}
Moreover, for any $Y\subset\Lambda$,
\begin{equation}\label{eq:TotInt}
 \sum_{X\subset Y}\sup_{z\in S_\rho}\norm{\Phi_z(X)}\le\sum_{x\in Y}\sum_{X\ni x}\sup_{z\in S_\rho}\norm{\Phi_z(X)}\le J_\Phi \, |Y| .
\end{equation}

Assumption~\ref{ass:A} ensures that the dynamics generated by the interaction $\Phi$ satisfies a Lieb-Robinson bound~\cite{LRB1,LRB2}. While it can be phrased for the inhomogeneous dynamics~\eqref{eq:Schroedinger}, we state it here for the frozen dynamics only. For any $Z\subset\Lambda$ let 
\begin{equation}
    \tau_t^{Z,s}(A) = \ep{\iu t H_{Z,s}}\, A \, \ep{-\iu t H_{Z,s}}, \qquad H_{Z,s}:=\sum_{X\subset Z}\Phi_s(X)\,. \label{eq:Hrestricted_def}
\end{equation}
For any $\muLR<\mu_*$, there is $\CLR>0$ and $v>0$ independent of $\Lambda$ such that for $Z\subseteq\Lambda$, $A\in\caA_Y$ with $Y\subseteq Z$, and $B\in\caA_X$ with $X\subseteq\Lambda$:
\begin{equation} \label{LR1}
 \norm{\left[\tau^{Z,s}_t(A),B\right]}\le \CLR\norm A\norm B \min\{|X|,|Y|\} \, \ep{\muLR(v|t|-d(X,Y))}
\end{equation}
for all $s\in(-\rho,1+\rho)$.

When $J_\Phi<\infty$, the interaction $\Phi$ is said to have exponential decay. In this work, we will also need to consider interactions with stretched exponential decay. Let $0<a<1$, which will be fixed throughout this work and set $D(Z)=(\diam(Z))^a$. The $\mu\geq 0$ local norm of a time-dependent interaction $[0,1]\ni s \mapsto G_s$  is defined by
\begin{equation}\label{eq:Interactions}
    \norm{G}_{\mu} = \sup_{x\in\Lambda} \sum_{Z\ni x} \ep{\mu D(Z)} \sup_{s\in [0,1]}\norm{G_s(Z)}\,.
\end{equation}
We will do operations to our interaction that cause a loss of decay, and will frequently make use of the trivial bound
\begin{equation}\label{trivial_norm_bound}
    \norm{G}_{\mu}\leq \norm{G}_{\mu'} \qquad \forall\, \mu\leq\mu'\,.
\end{equation}
We note that these local norms are norms on interactions rather than operators. While we made the distinction for the Hamiltonian $H$ and its interaction $\Phi$, we will use the same symbol for the other local Hamiltonians and their interactions, in order to simplify the notation.

Finally, the subadditivity of $r\mapsto r^a$ implies that
\begin{equation}\label{eq:subadd}
 D(X\cup Y)\le D(X)+D(Y)\quad\text{if }X\cap Y\neq\emptyset,\qquad \text{and}\quad D(Y_n)\le D(Y)+(2n)^a,
\end{equation}
where $Y_n=\{x\in \Lambda : d(x,Y)\leq n\}$ is the $n$-fattening of $Y$.

Beyond the analyticity and decay assumptions for the interaction, we will also need that the Hamiltonian has a spectral gap separating the low-lying spectrum from the higher energy values.

\begin{assum}\label{ass:G}
There is $\gamma>0$ such that for every $s\in[0,1]$,
\begin{equation*}
    \sigma(H_s) = \Sigma^1_s\cup \Sigma^2_s, \qquad \Sigma^1_s\cap\Sigma^2_s = \emptyset,
\end{equation*}
where
\begin{equation*}
    \inf\Sigma^2_s - \sup\Sigma^1_s \geq \gamma.
\end{equation*}
\end{assum}
\noindent We denote the spectral projection onto $\Sigma^1_s$ by $P_s$, and shall refer to it as a gapped ground state projection. 

\begin{thm}\label{thm:main}
Suppose Assumptions~\ref{ass:A} and~\ref{ass:G} hold, and let
\[
  0 < \xi < \frac{1}{9d+3}.
\]
There are constants $C_1, C_2, c > 0$ such that for every $\epsilon \in (0,1]$
there is a family of local Hamiltonians $S_\epsilon(s)$, $s \in [0,1]$, with
\begin{equation}\label{eq:S bound}
  \|S_\epsilon\|_{1/2} \le C_1 \epsilon ,
\end{equation}
and the following holds. Let $\Pi_\epsilon(s) = \ep{\iu S_\epsilon(s)} P_s \ep{-\iu S_\epsilon(s)}$. For any normalized $\psi_\epsilon(0) \in \operatorname{Ran}\Pi_\epsilon(0)$, there is
a family of normalized vectors $\varphi_\epsilon(s) \in \operatorname{Ran}\Pi_\epsilon(s)$
such that for all $X \subset \Lambda$ and $O \in \mathcal{A}_X$,
\begin{equation}\label{eq:main bound}
  \sup_{s\in[0,1]} \bigl| \langle \psi_\epsilon(s), O \psi_\epsilon(s)\rangle
  - \langle \varphi_\epsilon(s), O \varphi_\epsilon(s)\rangle \bigr|
  \le C_2 \, |X|^2 \, \|O\| \, e^{-c/\epsilon^{\xi}},
\end{equation}
where $\psi_\epsilon(s)$ is the solution of~\eqref{eq:Schroedinger} with initial
condition $\psi_\epsilon(0)$.
\end{thm}

\noindent The constants in Theorem~\ref{thm:main} are independent of the volume $\Lambda$ and of $\epsilon$. They depend on the lattice constant $c_\Gamma$ in~\eqref{eq: dim d} and the spatial dimension $d$, on the strength of the interactions $J_\Phi, J_\Phi^{(1)}$, the Lieb-Robinson constant and the spectral gap $\gamma$, on the radius of analyticity $\rho$, and on $\xi$.

Assumption~\ref{ass:A} could be relaxed from an exponentially decaying interaction to a stretched-exponentially decaying one as in~\eqref{eq:Interactions} with some fixed stretching exponent $a_*<1$. The argument that would be mainly affected is the proof of Proposition~\ref{prop:Iderivs} through Lemma~\ref{lem:small}, which would require $a<a_* b$. In turn, this would affect the optimal decay rate in the final result, which we believe would go from $\frac{1}{9d+3}$ to $\frac{a_*}{9d+3a_*}$.

\subsection{The superadiabatic dressing}\label{subsec:dressing}

To introduce the superadiabatic dressing, we begin by defining Hastings' quasiadiabatic generator. We consider the real filter function $W\in L^1(\bbR)$ introduced in~\cite{BMNS}. Its precise form will not be important, but it satisfies $\widehat W(\zeta)=-\iu/(\sqrt{2\pi} \, \zeta)$ for $|\zeta|\ge\gamma$, and $|W(t)|\le C\ep{-c|t|/\log^2(2+|t|)}$ for appropriately chosen positive constants. Fix any $b\in(a,1)$. Then, in particular, the decay bounds on $W$ imply that there are positive constants $C_W$ and $c_W$ so that
\begin{equation}\label{eq:Wdecay}
 |W(t)|\le C_W\ep{-c_W|t|^b}
\end{equation}
for all $t\in\bbR$. Then, for any $B\in \caA_\Lambda$, we can define the integral operator
\begin{align}
\caI_s(B)=\int_\bbR W(t) \, \tau^{\Lambda,s}_t(B)\,dt. \label{eq:Idef}
\end{align}
We use two facts from~\cite{BDF} which depend crucially on the gap Assumption~\ref{ass:G}, valid for real $s\in[0,1]$.
\begin{enumerate}[label=(F\arabic*),leftmargin=*]
\item \label{F1} $B-\iu[\caI_s(B),H_s]$ commutes with $P_s$ for any $B\in\caA_\Lambda$.
\item \label{F2} The Hastings' generator $K_s=\caI(\dot H_s)$ satisfies $\dot P_s=\iu[K_s,P_s]$.
\end{enumerate}

We now recall the iterative construction of~\cite{BDF}, which will be used to construct the operator $S_\epsilon(s)$ from Theorem~\ref{thm:main}. The idea is to construct, for any $n\in\bbN$, a unitary
\begin{equation}\label{eq:UnSn}
    U_n(s)=\ep{\iu S_n(s)}
    \quad\text{with }
    S_n(s)=\sum_{\alpha=1}^n\epsilon^\alpha A_\alpha(s),
\end{equation}
where the $A_\alpha$ are local Hamiltonians. It is chosen such that the dressed projection $\Pi_n(s)=U_n(s)P_sU_n(s)^*$ is the solution of
\begin{equation}\label{IVP}
    \iu\epsilon \dot\Pi_n(s)=[H_s+R_n(s),\Pi_n(s)],
\end{equation}
where $R_n(s)$ is a local Hamiltonian given by an interaction whose local norm is of order $\epsilon^{n+1}$. This is the local counterdiabatic term. 

The operator $S_n(s)$ is obtained by recursively solving a hierarchy of equations of the form
\begin{equation*}
 \left[ M_\alpha(s) + \iu[A_\alpha(s) , H_s], P_s\right] = 0,
\end{equation*}
for $\alpha=1,\dots,n$, where $M_\alpha$ is built from $A_1,\dots,A_{\alpha-1}$ and their $s$-derivatives. At fixed $s$, this equation has a solution
\begin{equation}\label{eq:As}
    A_\alpha(s) = -\caI_s(M_\alpha(s))
\end{equation}
by~\ref{F1}. The remaining task is to control the locality of this expansion at each order. Indeed, the map $\caI_s$ and its derivatives do map interactions to interactions, but the locality deteriorates at each step. We first continue with the superadiabatic expansion, defining $M_\alpha(s)$ and $R_n(s)$, for which the following lemma is useful.

\begin{lem}
    Let 
    \begin{equation}\label{eq:Xn}
    X_n(s) = \iu\epsilon  U_n(s)^*\dot U_n(s)-\epsilon K_s+H_s-U_n(s)^* \, H_s \, U_n(s).
\end{equation}
Then
\begin{equation}\label{eq:DEfor Pi}
    \iu\epsilon \dot\Pi_n(s) = [H_s,\Pi_n(s)] + U_n(s) \, [X_n(s),P_s] \, U_n(s)^*.
\end{equation}
\end{lem}
\begin{proof}
We temporarily drop the dependence on $n$ and $s$ from our notation. On the one hand, $U^*  U = \mathbbm{1}$ implies that $U^* \dot U = -\dot U^* U$ and so \ref{F2} yields
\begin{equation*}
    \iu\epsilon \dot \Pi = \iu\epsilon(\dot U PU^* + U P \dot U^*)  -\epsilon  U [K,P] U^*
    = \iu \epsilon U [U^*\dot U,P]U^* -\epsilon U [K,P] U^*.
\end{equation*}
On the other hand, $[H,P]=0$ implies
\begin{equation*}
    -[H,\Pi] = -U[U^* H U,P]U^* = U[H-U^* H U,P]U^*.
\end{equation*}
The sum of these two identities yields the claim.
\end{proof} 

At zeroth order, $U_0(s) = \mathbbm{1}$ and \eqref{eq:DEfor Pi} reduces to the parallel transport equation, so that $\Pi_0(s) = P_s$. At higher order, we recall the definition \eqref{eq:UnSn} of $S$ and use Duhamel's formula, 
\[\frac{d}{ds}\ep{\iu S}=\iu\int_0^1\ep{\iu(1-\lambda) S}\, \dot S\, \ep{\iu\lambda S}d\lambda,\] 
to get
\begin{align}\label{eq:twoformulas}
 \epsilon U^*\dot U & =\iu \epsilon \int_0^1\ep{-\iu\lambda S} \, \dot S \, \ep{\iu\lambda S}d\lambda=\iu \epsilon \sum_{k = 0}^{n-2}\frac{(-\iu)^k}{(k+1)!} \, \ad_S^k(\dot S) + \iu \epsilon  r_1, \\
\label{eq:twoformulasb}
 U^*HU&= H + \sum_{k = 1}^n \frac{(-\iu)^k}{k!}\, \ad_S^k(H) + r_3,
\end{align}
where 
\begin{align}
r_1&=\int_0^1\!\!\int_0^\lambda\frac{(\lambda-\lambda')^{n-2}}{(n-2)!} \, \ep{-\iu\lambda'S_n} \, (-\iu \, \ad_{S_n})^{n-1}(\dot S_n) \, \ep{\iu\lambda'S_n}d\lambda'd\lambda,\label{eq:rho1}\\
r_3&=\int_0^1\frac{(1-\lambda)^n}{n!} \, \ep{-\iu\lambda S_n} \, (-\iu  \, \ad_{S_n})^{n+1}(H) \, \ep{\iu\lambda S_n}d\lambda.\label{eq:rho3}
\end{align}
For $n=1$, the sum in~\eqref{eq:twoformulas} is empty and $r_1 = -\iu U^*\dot U$. Note that we stop both expansions so that all terms of order up to $\epsilon^n$ are kept explicitly. Since $S_n$ contains all orders of $\epsilon$ between $1$ and $n$, both remainders $\epsilon r_1,r_3$ are operators of order $\epsilon^{n+1}$. Plugging the expansions~\eqref{eq:twoformulas}-\eqref{eq:twoformulasb} into~\eqref{eq:Xn} and combining terms with the same power of $\epsilon$, we write 
\begin{equation}
    X_n = \sum_{\alpha = 1}^n\epsilon^\alpha X^{(\alpha)} + \tilde R_n. \label{eq:xn_by_eps}
\end{equation}
The remainder term 
\begin{equation}
    \tilde R_n = -\epsilon (r_1+r_2)-(r_3+r_4) \label{eq:defRtilde}
\end{equation}
gathers both~\eqref{eq:rho1} and \eqref{eq:rho3} as well as the higher order powers of $\epsilon$ arising from the summations in~\eqref{eq:twoformulas} and \eqref{eq:twoformulasb}, namely
\begin{align}
r_2&=\sum_{k=0}^{n-2}\frac{(-\iu)^k}{(k+1)!}\sum_{\substack{1\le j_i\le n\\ j_0+\dots+j_k\ge n}}\epsilon^{j_0+\dots+j_k} \, \ad_{A_{j_k}}\cdots\ad_{A_{j_1}}(\dot A_{j_0}),\label{eq:rho2}\\
r_4&=\sum_{k=1}^n\frac{(-\iu)^k}{k!}\sum_{\substack{1\le j_i\le n\\ j_1+\dots+j_k\ge n+1}}\epsilon^{j_1+\dots+j_k} \, \ad_{A_{j_k}}\cdots\ad_{A_{j_1}}(H).\label{eq:rho4}
\end{align}
We are left with gathering terms of equal order in $\epsilon$ in \eqref{eq:xn_by_eps}. We set $M_1=-K$ and define, for $\alpha\geq 2$,
\begin{align}
 M_\alpha&=-Q_\alpha-L_\alpha,\label{eq:Mdef}\\
 Q_\alpha&=\sum_{k=0}^{\alpha-2}\frac{(-\iu)^k}{(k+1)!}\sum_{j_0+\dots+j_k=\alpha-1}\ad_{A_{j_k}}\cdots\ad_{A_{j_1}}(\dot A_{j_0}),\label{eq:Q}\\
 L_\alpha&=\sum_{k=2}^\alpha\frac{(-\iu)^k}{k!}\sum_{j_1+\dots+j_k=\alpha}\ad_{A_{j_k}}\cdots\ad_{A_{j_1}}(H)\,.\label{eq:L}
\end{align}
As a consequence, we obtain
\begin{equation}\label{eq:recursion}
    X^{(\alpha)} = \iu[A_\alpha,H]+M_\alpha.
\end{equation}

We note that the labelling of the $Q$ terms differs from that in~\cite{BDF}. Clearly, $\epsilon K$ contributes to $X_n$ at first order, the terms $Q_\alpha$ arise from $U^*\dot U$, while $L_\alpha$, together with $\iu[A_\alpha,H]$, are the contributions from the expansion of $H-U^* H U$. Recalling the definition $A_\alpha = -\caI(M_\alpha)$, \ref{F1} and~\eqref{eq:recursion} imply
\begin{equation*}
    [X^{(\alpha)},P] = 0, \qquad \alpha = 1,\ldots,n.
\end{equation*}
Importantly, $M_\alpha$ depends on $A_1,\ldots, A_{\alpha-1}$ and their derivatives, and so \eqref{eq:As} is a recursive definition of $A_\alpha$, starting with $A_1 = \caI(K)$. By construction, $[X_n,P]=[\tilde R_n,P]$, and so
\begin{equation}\label{R_n}
    \iu\epsilon\dot\Pi_n=[H+R_n,\Pi_n], \qquad R_n=U_n\tilde R_nU_n^*.
\end{equation}

With these purely algebraic formulas in hand, the rest of the argument amounts to a precise analytical control of the locality and the strength of all the potentials $A_\alpha$ and their derivatives, as this will allow us to prove local norms bounds on $S_n$ and $R_n$ for proving Theorem~\ref{thm:main}. As mentioned above, every order $\alpha$ brings a loss of locality, which is expressed by a decreasing rate $\mu_\alpha$ of the interaction norm of $A_\alpha$, starting with $\mu_0 = 1$. Roughly speaking, after stopping the recursion at an appropriately chosen finite order $N$, we shall fix $\mu_N = 1/2$ and decompose the interval $[1/2,1]$ in $N$ equal intervals each with width of order $\delta_N\approx N^{-1}$. We will then use the recursive formulas to bound the local norm \eqref{eq:Interactions} of each $A_\alpha$ with decay parameter $\mu_\alpha=\mu_{\alpha-1}-\delta_N$, $\alpha = 1,\ldots,N$. More precisely, we will show that
\begin{equation*}
    \Vert \partial^\nu A_\alpha\Vert_{\mu_\alpha}\leq c_A \, \nu! \, (c N^{p_1})^{3\alpha + \nu -3},\qquad 0\leq \nu\leq N-\alpha,
\end{equation*}
for positive constants $c_A,c$ that are independent of $N,\,\Lambda$, and $p_1$ depending only on $a,b$ and the spatial dimension $d$, see Proposition~\ref{prop:MainTech}. Looking at~\eqref{eq:Q},\eqref{eq:L}, the other crucial bound for controlling the locality of $M_\alpha$ is the decay of multicommutators of interactions. A classic result, which we recall in Lemma~\ref{lem:comm}, is that for interactions $G$, $F_1,\ldots, F_k$:
\begin{equation*}
 \norm{\ad_{F_k}\cdots\ad_{F_1}(G)}_\mu
 \le \Big(\frac{Ck}{\mu'-\mu}\Big)^{dk/a}\norm G_{\mu'}\prod_{i=1}^k\norm{F_i}_{\mu'},
\end{equation*}
where $\mu'> \mu$. 

It is of course also instrumental to control the remainder terms $r_j$. The fact that the integral operator $\caI_s$ maps an interaction to a slightly less local interaction is one of its central properties, and one of the reasons why it was introduced in the first place, and it is the second main ingredient. Controlling derivatives of $\caI_s$ is the third ingredient. This is the content of Proposition~\ref{prop:Iderivs}, which we now turn to.

\section{Analyticity}\label{sec:analyticity}

In this section, we concentrate on the key new ingredients in the proof of our main theorem. A first convenient element is the local decomposition of the dynamics. While most references use the partial trace, we instead use a telescopic sum defined in terms of dynamics associated to Hamiltonians with increasing support. Using the notation from \eqref{eq:Hrestricted_def}, for any $A\in\caA_Y$, we write
\begin{equation*}
    \tau_t^{\Lambda,s}(A) = \tau_t^{Y,s}(A) + \sum_{n\geq 1}\left(\tau^{Y_n,s}_t(A)-\tau^{Y_{n-1},s}_t(A)\right),
\end{equation*}
and each summand is supported in $Y_n$. The second element is in the control of the $s$-derivatives of $\tau^{Y_n,s}_t(A)$. By Duhamel's formula,
\begin{equation}\label{eq:DuhamelDiff}
    \partial_s \tau^{Y_n,s}_t(A) = \int_0^t \tau^{Y_n,s}_u\left(\iu [\dot H_{Y_n,s}, \tau^{Y_n,s}_{t-u}(A)] \right) du.
\end{equation}
The Lieb-Robinson bound yields an estimate of the form
\begin{equation*}
    \Vert \partial_s \tau^{\Lambda,s}_t(A)\Vert \lesssim \Vert A\Vert  \, \vert t\vert  \, \vert Y\vert  \, (1+v\vert t\vert)^d,
\end{equation*}
where $\vert Y\vert (1+v\vert t\vert)^d$ is the volume of the light cone. While this estimate is fine by itself, the bounds obtained for higher derivatives by iterating~\eqref{eq:DuhamelDiff} deteriorate too quickly for us to obtain useful bounds for our purposes; the combinatorics of nested integrals, multicommutators and repeated Lieb-Robinson estimates are too large. This is what the proof of Lemma~\ref{lem:deriv of pieces} completely avoids, relying exclusively on analyticity, through the maximum principle and Cauchy's integral formula.

\subsection{Derivatives of $\caI$}

Let $A\in\caA_Y$ and for $n\in\bbN$ set
\begin{equation*}
\Delta^Y_n(t,s)(A)=\tau^{Y_n,s}_t(A)-\tau^{Y_{n-1},s}_t(A),
\end{equation*}
with $\Delta^Y_0(t,s)(A)=\tau^{Y,s}_t(A)$. Since $Y_n=\Lambda$ as soon as $n\ge\diam(\Lambda)$, $\Delta^Y_n$ vanishes for large $n$ and we have the finite telescoping sum
\begin{equation}\label{eq:tau telescope}
    \sum_{n\ge0}\Delta^Y_n(t,s)(A)=\tau^{\Lambda,s}_t(A).
\end{equation}
Importantly, $\Delta^Y_n(t,s)(A)\in\caA_{Y_n}$, so the sum is a local decomposition of $\tau_t^{\Lambda,s}(A)$. The Lieb-Robinson bound provides the following decay estimate.

\begin{lem}\label{lem:small}
Let $s\in(-\rho,1+\rho)$, $A\in\caA_Y$ for some $Y\subseteq \Lambda$ and $n\ge1$. Then 
\[\Vert \Delta^Y_n(t,s)(A) \Vert\le e^Y_n(t)\norm A,\] 
where
\[
 e^Y_n(t)=\min\big\{2, \CLR  \, J^{(1)}_{\Phi} \, |Y_n| \, |t| \, \ep{\muLR(v|t|-n)}\big\}.
\]
\end{lem}
\noindent For simplicity, we also set $e^Y_0(t)=2$.
\begin{proof}
The bound by two is trivial as dynamics are automorphisms. As $s$ is fixed in this result and the Lieb-Robinson constants are all uniform in $s$, we temporarily drop the $s$ dependence. Since
\begin{equation*}
    \frac{d}{dr}\Big[\tau^{Y_n}_r\big(\tau^{Y_{n-1}}_{t-r}(A)\bigr)\Big]
    =\tau^{Y_n}_r\Big(\iu\bigl[H_{Y_n}-H_{Y_{n-1}} \, , \,  \tau^{Y_{n-1}}_{t-r}(A)\big]\Big),
\end{equation*}
we immediately have that
\begin{equation}\label{eq:Delta int}
  \Delta^Y_n(t,s)(A)=\int_0^t\tau^{Y_n}_r\Bigl(\iu \bigl[H_{Y_n}-H_{Y_{n-1}} \, , \, \tau^{Y_{n-1}}_{t-r}(A)\bigr]\Bigr)dr.   
\end{equation}
The operator $H_{Y_n}-H_{Y_{n-1}}$ is the sum of the terms $\Phi(X)$ with $X\subset Y_n,X\not\subset Y_{n-1}$. Each such set contains a point $z_X$ with $d(z_X,Y)\geq n$ and so
\begin{equation*}
     d(X,Y)\ge d(z_X,Y)-\diam (X)\geq n-\diam(X).
\end{equation*}
Applying~\eqref{LR1} to $B=\Phi(X)$,
\begin{equation*}
    \norm{\left[\Phi(X) \, , \, \tau^{Y_{n-1}}_{t-r}(A)\right]}\le \CLR\norm A|X| \, \ep{\muLR(v|t|-n)}  \, \ep{\muLR\diam(X)}\norm{\Phi(X)}
\end{equation*}
and by Assumption~\ref{ass:A}
\begin{equation*}
    \sum_{X\subset Y_n,X\not\subset Y_{n-1}}|X| \, \ep{\muLR\diam (X)}\norm{\Phi(X)}\le\sum_{z\in Y_n}\sum_{X\ni z}|X| \, \ep{\mu_*\diam (X)}\norm{\Phi(X)}\le |Y_n|  \, J^{(1)}_{\Phi}.
\end{equation*}
The claim follows from this and~\eqref{eq:Delta int}.
\end{proof}

\begin{defn}\label{def:djI}
For an interaction $G$, possibly depending on $s$, and $j\in\bbN\cup \{0\}$, let $(\partial^j\caI)_s[G]$ be the interaction defined by
\begin{equation*}
 (\partial^j\caI)_s[G](Z)=\sum_{(Y,n):Y_n=Z}\int_\bbR W(t)\big(\partial_s^j \Delta^Y_n(t,s)\bigr)(G(Y)) \, dt
\end{equation*}
and let $\caI_s[G] = (\partial^0\caI)_s[G]$.
\end{defn}
\noindent Note that the derivatives on the right hand side act only on the dynamics defining $\Delta^Y_n(t,s)$ while the argument $G(Y)$ is kept fixed.

By the telescoping property from~\eqref{eq:tau telescope}, it follows that
\begin{equation*}
    \sum_Z\caI_s[G](Z)=\caI_s(G).
\end{equation*}
Lemma~\ref{lem:deriv of pieces} below justifies differentiating under the integral and we have in general that
\begin{equation}\label{eq:leibI}
 \partial_s^k\bigl(\caI_s[G_s]\bigr)=\sum_{j=0}^k\binom kj(\partial^j\caI)_s[\partial_s^{k-j}G_s].
\end{equation}
Controlling the derivatives above is crucial and in the case of $\partial^j\caI$, reduces to controlling $\partial_s^j \Delta^Y_n(t,s)(A)$ for $A\in\caA_Y$. This is the content of the following lemma.

\begin{lem}\label{lem:deriv of pieces}
Let $Y\subset\Lambda$ and $A\in\caA_Y$. Then for any $n\ge0$, $j\ge0$ and $t\in\bbR$,
\begin{equation*}
    \norm{\partial^j_s\Delta^Y_n(t,s)(A)}
    \le 4j! \, \big(C_1\, |Y_n| \, (1+|t|)\big )^j \, (e_n^Y(t))^{1/3} \, \norm A
\end{equation*}
for all $s\in[0,1]$, where $C_1= 8 \rho^{-1}\max\{1,J_\Phi\}$ and $\rho$ is the radius of analyticity.
\end{lem}
For fixed $t,n$ and $Y\subset\Lambda$, the map $s\mapsto\tau_t^{Y_n,s}(A)$ can be extended from real $s$ to the complex neighbourhood $S_\rho$ by Assumption~\ref{ass:A}. As such, the function $f(z)=\Delta^Y_n(t,z)(A)$ is a holomorphic operator-valued function on $S_\rho$, since $H_{Y_n}(z)$ and $H_{Y_{n-1}}(z)$ are finite sums of such functions. We combine the Lieb-Robinson bound on the real axis and a crude bound in the complex plane with Lemma~\ref{lem:twoconst} to obtain an estimate of $\norm{f(z)}$ on an appropriate circle. Cauchy's integral formula then yields a bound on the norm for any derivative of $f$.

\begin{figure}
    \centering
\begin{tikzpicture}[scale=0.8,>=stealth,font=\small]
 \def\R{2.6}
 \fill[gray!8] (-\R,-\R) rectangle (\R,\R);
 \draw[gray!70!black] (-\R,-\R) rectangle (\R,\R);
 \fill[orange!12] (-\R,0) arc[start angle=180,end angle=0,radius=\R] -- cycle;
 \fill[orange!12] (-\R,0) arc[start angle=180,end angle=360,radius=\R] -- cycle;
 \draw[->,gray] (-3.6,0) -- (4.3,0) node[above left,black] {$\operatorname{Re}(z)$};
 \draw[very thick,blue!70!black] (\R,0) arc[start angle=0,end angle=180,radius=\R];
 \draw[very thick,blue!70!black] (\R,0) arc[start angle=0,end angle=-180,radius=\R];
 \draw[line width=2pt,red!75!black] (-\R,0) -- (\R,0);
 \draw[thick,dashed,green!45!black] (0,0) circle[radius=\R/2];
 \fill (0,0) circle[radius=1.5pt];
 \node[below=2pt] at (0,0) {$s$};
 \fill (-\R,0) circle[radius=1.5pt] node[below left] {$s-\eta$};
 \fill (\R,0) circle[radius=1.5pt] node[below right] {$s+\eta$};
 \draw[<->] (0,0) -- ({\R*cos(115)},{\R*sin(115)}) node[pos=0.78,above right=-1pt] {$\eta$};
 \draw[<->,green!45!black] (0,0) -- ({\R/2*cos(-50)},{\R/2*sin(-50)}) node[midway,below left=-1pt] {$\tfrac\eta2$};
 \fill (2.2,1.39) circle[radius=1.7pt] node[left=1pt] {$z$};
 \fill (2.2,0) circle[radius=1.3pt];
 \node[below] at (2.2,0) {$s'$};
 \draw[densely dotted,thick] (2.2,0) -- (2.2,1.39);
 \node at (-1.55,1.05) {$D^+$};
 \node at (-1.55,-1.05) {$D^-$};
 \node[blue!70!black] at ({(\R+0.3)*cos(140)},{(\R+0.3)*sin(140)}) {$F$};
 \node[blue!70!black] at ({(\R+0.3)*cos(-140)},{(\R+0.3)*sin(-140)}) {$F$};
 \node[red!75!black,above] at (-1.0,0) {$E$};
\end{tikzpicture}
\caption{The domain in $\bbC$, and the arcs $E,F$ used in the proof of Lemma~\ref{lem:deriv of pieces}}
    \label{fig:Analyticity}
\end{figure}
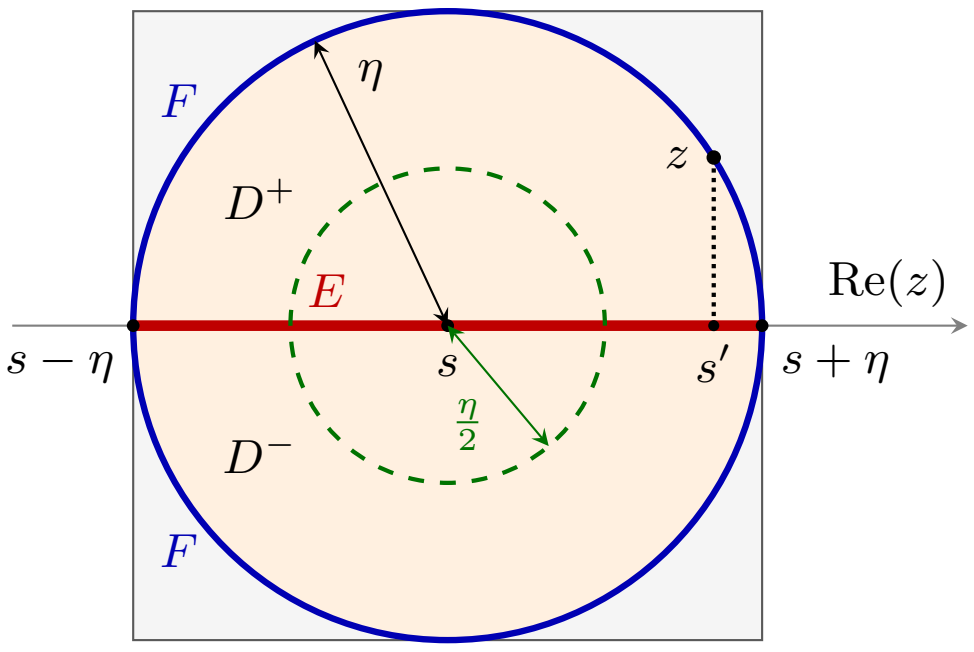

\begin{proof}
Fix $s\in [0,1]$. The strategy is to apply Lemmas~\ref{lem:twoconst}-\ref{lem:hm} to the function $f(z)=\Delta^Y_n(t,z)(A)$ for $ \quad z\in D^{\pm}$, i.e. the upper or lower half-disk centered at $s$ of radius
\begin{align}
    \eta=\min\left\{\frac\rho4,\frac{\rho}{4J_\Phi \, |Y_n| \, (1+|t|)}\right\} \,, \label{eq:eta}
\end{align}
see Figure~\ref{fig:Analyticity}. Labelling the boundary component of $D^{\pm}$ on the real axis by $E$, and the semicircle component above (resp. below) the real axis by $F$, we will prove that 
\begin{align}
    \begin{cases}
        \norm{f(z)} \le m, & z\in E, \\
        \norm{f(z)} \le M, & z\in F
    \end{cases} \label{eq:circle_estimate}
\end{align}
where 
\begin{equation}
    m = e^Y_n(t)\norm A \quad\text{and}\quad M = 2\mathrm e \, \Vert A\Vert. \label{eq:m-constants}
\end{equation}
Since the bound~\eqref{eq:Bound on HM} from Lemma~\ref{lem:hm} is invariant under scaling the radius, the harmonic measure of $E$ relative to $D^{\pm}$ satisfies $\omega\ge\frac13$ on the half circle of radius $\eta/2$, and so Lemma~\ref{lem:twoconst} implies
\begin{equation*}
    \norm{f(z)} \le m^{1/3} M^{2/3} \le 4 (e_n^Y(t))^{1/3} \norm A
\end{equation*}
on the circle $|z-s|=\eta/2$. Cauchy's integral formula on that circle then yields
\begin{equation*}
    \Vert f^{(j)}(s) \Vert \le 4j! \,(2/\eta)^j \, (e_n^Y(t))^{1/3} \norm A,
\end{equation*}
and the claim follows from using $|Y_n|(1+|t|)\ge1$ to bound
\begin{equation*}
    \frac2\eta=\max\Bigl\{\frac8\rho,\frac{8J_\Phi|Y_n|(1+|t|)}{\rho}\Bigr\}\le C_1 \, |Y_n| \, (1+|t|)\,.
\end{equation*}

It remains to prove~\eqref{eq:circle_estimate},~\eqref{eq:m-constants}. The bound for $z\in E$ is immediate from Lemma~\ref{lem:small}.  We use the analyticity of the interaction $\Phi$ to get the bound for $z\in F$. First, every point $w$ of the closed half-disc $\overline{D^+}$ satisfies $|w - s| \le \eta \le \rho/4$, so that the disc of radius $\rho/2$ around $w$ is contained in $S_\rho$. Cauchy's integral formula on its boundary therefore yields
\begin{equation*}
    \|\Phi'_w(X)\| \le \frac{2}{\rho} \sup_{z \in S_\rho} \|\Phi_z(X)\|,
\end{equation*}
for any finite set $X$. We now pick $s'\in E$ and $z = s' + \iu y \in F$; the segment $\{s' + \iu\tau : \tau\in[0,y]\}$ connecting $s'$ to $z$ lies in $\overline{D^+}$. Integrating $\Phi'$ along this segment, we obtain
\begin{equation}\label{eq:diff oh Hz}
  \|H_{Z,z} - H_{Z,s'}\|
  \le \sum_{X \subset Z} \|\Phi_z(X) - \Phi_{s'}(X)\|
  \le 2 J_\Phi \, \frac{|y|\,|Z|}{\rho}
\end{equation}
for any finite $Z$. The case $z\in D^-$ is treated analogously. In order to control $\tau^{Z,z}_t(A)$, we compare $\ep{\iu t H_{Z,z}}$ with the unitary $\ep{\iu t H_{Z,s'}}$. The function
\begin{equation*}
    \Omega(t)=\ep{-\iu t H_{Z,s'}}\ep{\iu t H_{Z,z}}
\end{equation*}
satisfies $-\iu \Omega'(t)= \ep{-\iu t H_{Z,s'}} \, (H_{Z,z}-H_{Z,s'}) \, \ep{\iu t H_{Z,s'}} \, \Omega(t)$, for which Gr\"onwall's estimate implies
\begin{equation*}
    \norm{\ep{\iu t H_{Z,z}}}
    =\norm{\Omega(t)}\le \ep{|t|\Vert H_{Z,z}-H_{Z,s'}\Vert}.
\end{equation*}
Consequently, \eqref{eq:diff oh Hz} yields
\begin{equation}\label{tau_Z_bound}
    \Vert \tau^{Z,z}_t(A) \Vert \le \ep{4J_\Phi \, |t| \, |y| \, |Z|/\rho}\norm A.
\end{equation}
The choice of $\eta$ in \eqref{eq:eta} is made so that
\begin{equation*}
    \frac{4J_\Phi \, |t| \, |y| \, |Z|}{\rho}\leq \frac{\vert t\vert}{1+\vert t\vert}<1
\end{equation*}
where we use that $\vert y\vert\leq \eta$. Invoking \eqref{tau_Z_bound} with $Z=Y_n$ and $Z=Y_{n-1}$, we conclude
$\norm{f(z)}\le2\mathrm{e}\norm A$ 
for all $z\in B_\eta$, which is the second inequality in \eqref{eq:circle_estimate}.
\end{proof}

From here, the following proposition is a straightforward exercise. Recall that $b\in(a,1)$ is the stretching exponent in the decay of the weight function $W$, see~\eqref{eq:Wdecay}.
\begin{prop}\label{prop:Iderivs}
There is $C>0$ independent of $\Lambda$ such that for any interaction $G$, all $\mu,\delta>0$ for which $\mu+\delta\le1$, and all $j\ge0$,
\begin{equation*}
    \norm{(\partial^j\caI)[G]}_\mu \le C^{j+1}j! \,(j+2)^{(d+1)(j+2)/b} \, \kappa^{(a)}_{d(j+1)}(\delta) \norm{ G}_{\mu+\delta},
\end{equation*}
where $\kappa^{(a)}_{d(j+1)}(\delta)$ is defined in Lemma~\ref{lem:abs}.
\end{prop}

\noindent We note that, up to appropriately increasing the constant $C$, $\kappa^{(a)}_{d(j+1)}(\delta) \leq C^{j+1}\big(\frac{j+1}{\delta}\big)^{d(j+1)/a}$. As a consequence, all of the prefactors behave as $(C/\delta)^{c(j+1)}(j+2)^{c(j+2)}$. This explicit $j$-dependence of the strength of the interaction $(\partial^j\caI)[G]$, given only a loss of locality $\delta$, will be essential in the rest of this section. 

\begin{proof}
In order to bound 
\[\sum_{Z\ni x}\ep{\mu D(Z)}\Vert (\partial^j\caI)[G](Z) \Vert,\] 
we recall that by Definition~\ref{def:djI} of $\partial^j\caI$, any $Z$ in the sum is of the form $Z = Y_n$ for a pair $(Y,n)$. By~\eqref{eq:subadd} and Lemma~\ref{lem:deriv of pieces},
\begin{equation}\label{eq:startsum}
 \sum_{Z\ni x}\ep{\mu D(Z)}\norm{(\partial^j\caI)[G](Z)}\le 4j! \, C_1^j \sum_{n\ge0}\ep{\mu \,  (2n)^a}\sum_{Y:\,x\in Y_n}\ep{\mu D(Y)}\norm{G(Y)} \, |Y_n|^j \, T_n,
\end{equation}
where 
\[T_n=\int_\bbR |W(t)|\, (1+|t|)^j\, (e_n^Y(t))^{1/3}\, dt.\] 
We claim that $T_n$ has a sufficient stretched-exponential decay to absorb both the stretched-exponential growth of the prefactor in \eqref{eq:startsum} and the additional polynomial factor arising from $\vert Y_n\vert$.

For $|t|\le\frac{n}{2v}$ we have $v|t| - n\leq -\frac{n}{2}$ and so $e_n^Y(t)$ in Lemma \ref{lem:small} can be bounded as
\begin{equation*}
    e_n^Y(t)\le \CLR \, J_\Phi^{(1)} \, |Y_n| \, \frac{n}{2v} \, \ep{-\muLR n/2}.
\end{equation*}
The short time contribution to $T_n$ is therefore bounded above by
\begin{equation*}
     \norm W_1\left(1+\frac{n}{2v}\right)^j\left(\CLR \, J_\Phi^{(1)} \, \frac{n}{2v} \, |Y_n| \, \right)^{1/3}\ep{-\muLR n/6}.
\end{equation*}
For $|t|>\frac{n}{2v}$ we use $e_n^Y(t)\le2$ and~\eqref{eq:Wdecay} to obtain the bound
\begin{equation*}
    2^{1/3}\int_{|t|>n/(2v)}|W(t)| \, (1+|t|)^j \, dt
    \le 2^{4/3}\, C_W\, \ep{-\frac{c_W}{2}(\frac{n}{2v})^b} \int_0^\infty(1+t)^j\, \ep{-c_Wt^b/2} \, dt.
\end{equation*}
By Lemma~\ref{lem:abs}
\begin{equation*}
     (1+t)^j\ep{-c_Wt^b/2}
     \le\kappa^{(b)}_{j+2}(c_W/2) \, (1+t)^{-2},
\end{equation*}
which is integrable at $\infty$, and we note that
\begin{equation*}
    \kappa^{(b)}_{j+2}(c_W/2) \leq C^{j+1} \, (j+2)^{(j+2)/b}.
\end{equation*}
Hence, the long-time contribution to the integral is bounded by
\begin{equation*}
    C^{j+1}\, (j+2)^{(j+2)/b} \, \ep{-c_W'n^b},
\end{equation*}
where $c_W'=\frac{c_W}{2(2v)^b}$. Altogether, for all $n\ge0$,
\begin{equation}\label{eq:Tn}
 T_n\le C^{j+1}\left[(1+n)^{j+1}|Y_n|^{1/3}\ep{-\muLR n/6}+(j+2)^{(j+2)/b}\ep{-c_W'n^b}\right].
\end{equation}

Now, \eqref{eq:startsum} has one additional $|Y_n|^j$ so we bound both terms of~\eqref{eq:Tn} at once by estimating
\begin{align*}
    |Y_n|^{j+1} &\le
    c_\Gamma^{j+1} \, (1+\diam(Y))^{d(j+1)}\, (1+2n)^{d(j+1)} \\
    &\le
    c_\Gamma^{j+1} \, \kappa^{(a)}_{d(j+1)}(\delta) \, \ep{\delta D(Y)} \, (1+2n)^{d(j+1)},
\end{align*}
where we used Lemma~\ref{lem:abs}. We can now carry out the sum over $Y$ in~\eqref{eq:startsum} and obtain
\begin{equation*}
    \sum_{Y:\,x\in Y_n}\ep{(\mu+\delta) D(Y)}\norm{G(Y)}
    \leq \sum_{y\in B_n(x)}\sum_{Y\ni y}\ep{(\mu+\delta) D(Y)}\norm{G(Y)}
    \leq c_\Gamma(1+n)^d\norm{G}_{\mu+\delta}.
\end{equation*}
Collecting everything, we have
\begin{equation*}
    \sum_{Z\ni x}\ep{\mu D(Z)}\norm{(\partial^j\caI)[G](Z)}
    \le C^{j+1}j! \, \kappa^{(a)}_{d(j+1)}(\delta)\norm{G}_{\mu+\delta}\sum_{n\geq 0}(1+n)^d \, (1+2n)^{d(j+1)} \, \ep{\mu(2n)^a}(S_1 + S_2),
\end{equation*}
where 
\begin{equation*}
    S_1 = (1+n)^{j+1} \, \ep{-\muLR n/6} \quad\text{and}\quad
    S_2 = (j+2)^{(j+2)/b} \, \ep{-c_W'n^b}.
\end{equation*}
For $S_1$, we use Lemma \ref{lem:abs} to obtain
\begin{equation*}
    (1+n)^d \, (1+2n)^{d(j+1)} \, (1+n)^{j+1}\leq(1+2n)^{(d+1)(j+2)}
    \leq \left(\frac{2(d+1)(j+2)}{bc}\right)^{(d+1)(j+2)/b}\ep{c(2n)^b}.
\end{equation*}
This yields a convergent sum over $n$ when multiplied by $\ep{-\mu_{\mathrm{LR}}n/6}$. For $S_2$, the same calculation yields
\begin{equation*}
    (1+n)^d \, (1+2n)^{d(j+1)}\leq (1+2n)^{d(j+2)}\leq \left(\frac{2d(j+2)}{bc}\right)^{d(j+2)/b}\ep{c(2n)^b}.
\end{equation*}
This is multiplied first by a prefactor $(j+2)^{(j+2)/b}$, which brings the total power again to $(j+2)^{(d+1)(j+2)/b}$, while $c$ can be chosen small enough to ensure that $\ep{c(2n)^b-c_W'n^b}\leq\ep{-c_W'n^b/2}$. The sum over $n$ is again convergent since $a<b$. This yields the claim after redefining $C$ one last time.
\end{proof}

In the next section, we will use an inductive argument to prove locality estimates for (derivatives of) $A_\alpha$ associated to the expansion $S_N$ from \eqref{eq:UnSn} at a fixed value $N$. The induction is organized so that the locality parameter $\mu$ decreases  by an amount $\delta \approx N^{-1}$ at each step of the induction. This is the regime of the following corollary.

\begin{cor}\label{cor:Ipowers}
There is a constant $C>0$ independent of $\Lambda$ such that if $N\ge2$, $1/(8N)\le\delta\le1$ and $\mu>0$ are such that $\mu+\delta\le1$, then for any interaction G and for all $0\le j\le N$,
\begin{equation*}
    \norm{(\partial^j\caI)[G]}_{\mu}\le j!\,C^{j+1}N^{p_1 j+p_0}\norm{G}_{\mu+\delta},\qquad p_1=\frac{d+1}b+\frac{2d}a,\quad p_0=\frac da.
\end{equation*}
\end{cor}
\begin{proof}
This follows from Proposition~\ref{prop:Iderivs} with an appropriate bound on $(j+2)^{(d+1)(j+2)/b} \, \kappa^{(a)}_{d(j+1)}(\delta)$. Firstly, there exists $C>0$ sufficiently large such that
\begin{equation*}
    (j+2)^{(d+1)(j+2)/b}\leq C^{j+1}N^{j(d+1)/b},
\end{equation*}
where we use that $(j+2)^{2(d+1)/b}\leq C^{j+1}$ and $j+2\leq 2N$. Similarly, we have $(j+1)^{d(j+1)/a} \leq C^{j+1}N^{dj/a}$. Since $\delta\geq 1/(8N)$, this implies that
\begin{align}\label{kappa_bound}
     \kappa^{(a)}_{d(j+1)}(\delta) = \left(\frac{2d(j+1)}{a\delta}\right)^{d(j+1)/a} &\leq C^{j+1}  (d \, (j+1) \, N)^{d(j+1)/a}\leq C^{j+1}N^{dj/a} N^{d(j+1)/a},
\end{align}
again, for $C$ sufficiently large, but independent of $N$.
\end{proof}

\noindent While this bound will be used repeatedly below, the base case in the proof of Proposition~\ref{prop:MainTech} uses $\delta= 1/8$. For this choice, one does not need the factor of $N^{p_0}$ to bound $\kappa^{(a)}_{d(j+1)}(1/8)$ in \eqref{kappa_bound}, and so one has instead
\begin{equation}\label{eq:Nfreebound}
    \norm{(\partial^j\caI)[G]}_{\mu}\le j!\,C^{j+1}N^{p_1 j}\norm{G}_{\mu+1/8}.
\end{equation}

\subsection{Control of $A_\alpha$ and their derivatives}

We turn to the central estimate of the argument, namely the locality bound of the potentials $\partial^\nu A_\alpha$. In this section, fix $N\geq 2$ and set $\delta = \frac{1}{8(N-1)}$. Let $\mu_0 = 1,\mu_1 = 3/4$ and for $\alpha=2,\ldots,N$, define
\begin{equation*}
    \mu_\alpha = \mu_{\alpha-1}-2\delta.
\end{equation*}
In particular, note that $\mu_N=1/2$ regardless of the value of $N$. 

\begin{prop}\label{prop:MainTech}
Let $N\geq 2$. There exist constants $c_\beta>c_A>0$ independent of $N$ and $\Lambda$ such that if
\begin{equation}\label{eq:def beta}
    \beta = c_\beta N^{p_1},
\end{equation}
then for all $\alpha=1,\ldots,N-1$ and all $\nu = 0,\ldots,N-\alpha$
\begin{equation}\label{eq:Aalpha-3}
    \Vert \partial^\nu A_\alpha\Vert_{\mu_\alpha}\leq c_A \, \nu! \, \beta^{3\alpha + \nu -3}.
\end{equation}
\end{prop}

\begin{proof}
The proof is by induction on $\alpha$. We start with the case $\alpha = 1$. Recalling~\eqref{eq:As} and $M_1 = -K$, see \ref{F2}, one has
\begin{equation*}
    A_1 = -\caI(M_1) = \caI(\caI(\dot H)).
\end{equation*}
Since $\mu_0-1/8=\mu_1+1/8$, we can use~\eqref{eq:leibI} and \eqref{eq:Nfreebound} to bound
\begin{equation}\label{M1_derivative}
\norm{\partial^\lambda M_1}_{\mu_1+1/8}
\le\sum_{k=0}^\lambda\binom\lambda k k!\,C^{k+1}N^{p_1 k}\norm{\partial^{\lambda - k +1}\Phi}_{\mu_0},
\end{equation}
where $\Phi$ is the interaction defining $H$ and satisfies Assumption~\ref{ass:A}. Once again applying Cauchy's integral formula with the circle of radius $\rho/2$ around any $s\in[0,1]$ yields
\[\Vert \partial_s^\ell\Phi_s(X) \Vert \le \ell! \,(2/\rho)^\ell \sup_{z\in S_\rho}\norm{\Phi_z(X)}\] 
for any finite set $X$. Choosing $C_* > 0$ so that $\ep{\mu D(X)}\le C_*\ep{\mu_*\diam(X)}$ for any $\mu\le1$ and $X$, one then immediately obtains
\begin{equation}\label{eq:Hderiv}
 \norm{\partial^\ell\Phi}_\mu\le C_H \, \ell!\,(2/\rho)^\ell
\end{equation}
where $C_H=C_*J_\Phi$. Hence,
\begin{equation}\label{M1_final_bound}
\norm{\partial^\lambda M_1}_{\mu_1+1/8}
\le C  C_H\frac{2}{\rho}\sum_{k=0}^\lambda\binom\lambda k \,  k! \, (\lambda - k +1)! \,  (CN^{p_1})^{k} \, \left(\frac{2}{\rho}\right)^{\lambda - k}
\le C \, \lambda! \, (CN^{p_1})^{\lambda} 
\end{equation}
where in the last bound we used that the constant $C$ in \eqref{M1_derivative} can be chosen so that $2/\rho\leq CN^{p_1}/2$ and $\sum_{j=0}^\lambda(j + 1)2^{-j}\leq\sum_{j=0}^\infty(j + 1)2^{-j}= 4$. We note that the constant $C$ in the estimate is independent of the volume and of $N$, see Corollary~\ref{cor:Ipowers}.

Fixing $0\leq \nu\leq N-1$, the desired bound on $\|\partial^\nu A_1\|_{\mu_1}$ follows from a similar argument as used to bound the local norm of $\partial^\lambda M_1$. Namely, since $\mu_1=\mu_0-1/4$, applying ~\eqref{eq:leibI} and~\eqref{eq:Nfreebound} with \eqref{M1_final_bound} then gives that there is $C>0$ so that
\begin{align*}
\norm{\partial^\nu A_1}_{\mu_1}
& \leq \sum_{j=0}^\nu \binom \nu j \norm{(\partial^j \caI)[\partial^{\nu-j} M_1]}_{\mu_1} \leq C^2 \, \nu! \, (\nu+1) \, (CN^{p_1})^{\nu}
\le c_A \, \nu! \, (c_\beta N^{p_1})^{\nu}.
\end{align*}
Note that since $\nu+1\leq 2^\nu$, the final inequality follows after choosing $c_A=C^2$ and $c_\beta \geq \max\{2C,c_A\}$. Hence, \eqref{eq:Aalpha-3} holds for $\alpha=1.$

For the induction step, recall that $A_\alpha = -\caI(M_\alpha)$ for all $\alpha$, see~\eqref{eq:As}, and $\delta=\frac{1}{8(N-1)}$. The estimate~\eqref{eq:Aalpha-3} follows a similar strategy as the $\alpha=1$ case, using instead the general bound in Corollary~\ref{cor:Ipowers}. Indeed, if one shows that for all $\alpha\geq 2$ and $0\leq \lambda\leq N-\alpha$
\begin{equation}\label{eq:dM}
   \norm{\partial^\lambda M_\alpha}_{\mu_\alpha+\delta} \leq c_A  \lambda! \, N \, \beta^{3\alpha + \lambda - 4},
\end{equation}
then invoking~\eqref{eq:leibI} and Corollary~\ref{cor:Ipowers} gives
\begin{equation*}
    \norm{\partial^\nu A_\alpha}_{\mu_\alpha}
    \leq \sum_{j=0}^\nu\binom{\nu}{j}\norm{(\partial^j\caI)[\partial^{\nu-j}M_\alpha]}_{\mu_\alpha}
    \leq c_A  C \, \nu! \, N^{p_0 + 1} \, \beta^{3\alpha + \nu -4}\sum_{j=0}^\nu\left(\frac{CN^{p_1}}{\beta}\right)^j.
\end{equation*}
The geometric series is bounded above by $2$ since we assume $c_\beta\geq 2C$, and~\eqref{eq:Aalpha-3} follows from $N^{p_0+1}\leq N^{p_1}\leq \frac{\beta}{2C}$. Hence, we are left to prove~\eqref{eq:dM}, which amounts to obtaining sufficient bounds on $Q_\alpha,\,L_\alpha$ by the definition~\eqref{eq:Mdef} of $M_\alpha$.

Assume that the claim holds for $A_j$ for all $j<\alpha$. We recall the trivial bound on the local norms \eqref{trivial_norm_bound} and note that, in particular, it can be applied to the decay parameters coming from the decreasing sequence $(\mu_{j})_{j=0}^{\alpha}$. We start with bounding  
\[
\|\partial^\lambda Q_\alpha\|_{\mu_\alpha+\delta}\leq \sum_{k=0}^{\alpha-2}\frac{1}{(k+1)!}\sum_{j_0+\dots+j_k=\alpha-1}\|\partial^\lambda \ad_{A_{j_k}}\cdots\ad_{A_{j_1}}(\dot A_{j_0})\|_{\mu_\alpha+\delta},
\]
where $j_i \in \bbN$. The $k=0$ term is just $\dot A_{\alpha - 1}$ for which the induction assumption immediately gives for all $\lambda\leq N-\alpha$,
\begin{equation}\label{eq:d A}
    \norm{\partial^{\lambda + 1} A_{\alpha - 1}}_{\mu_{\alpha}+\delta}\leq \norm{\partial^{\lambda + 1} A_{\alpha - 1}}_{\mu_{\alpha-1}}
    \leq c_A \, (\lambda + 1)! \, \beta^{3\alpha+\lambda-5} \leq c_A \, \lambda! N\, \beta^{3\alpha+\lambda-5} ,
\end{equation}
and the last bound is introduced to simplify expressions later on. For the terms with $k\geq 1$, we consider a fixed $(k+1)$-tuple $(j_0,\ldots,j_k)$ such that $\sum_{i=0}^k j_i = \alpha -1$. Distributing $\lambda$ derivatives yields a sum over all weak compositions $\lambda_0 + \cdots + \lambda_k = \lambda$ of $\lambda$, of multicommutators of $\partial^{\lambda_i}A_{j_i}$ with $\partial^{\lambda_0+1}A_{j_0}$, with each term appearing $\binom{\lambda}{\lambda_0,\ldots,\lambda_k}$ times, namely
\begin{equation}\label{multicommutator_derivative}
\partial^\lambda \ad_{A_{j_k}}\cdots\ad_{A_{j_1}}(\dot A_{j_0}) = \sum_{\substack{(\lambda_0,\ldots,\lambda_k)\in \bbN_0^{k+1} \\ \lambda_0+\cdots +\lambda_k = \lambda}}\binom{\lambda}{\lambda_0,\ldots,\lambda_k} \, \ad_{\partial^{\lambda_k}A_{j_k}}\cdots\ad_{\partial^{\lambda_1}A_{j_1}}(\partial^{\lambda_0+1}A_{j_0}).
\end{equation}
Each term in the sum above can be bounded in the $(\mu_{\alpha} + \delta)$-norm using Lemma~\ref{lem:comm}, namely
\begin{align*}
\|\ad_{\partial^{\lambda_k}A_{j_k}}\cdots\ad_{\partial^{\lambda_1}A_{j_1}}(\partial^{\lambda_0+1}A_{j_0})\|_{\mu_{\alpha}+\delta} & \leq \left(8Ck(N-1)\right)^{dk/a}\|\partial^{\lambda_0+1} A_{j_0}\|_{\mu_{\alpha-1}}\prod_{i=1}^k\|\partial^{\lambda_i}A_{j_i}\|_{\mu_{\alpha-1}} \\
   & 
    \le c_A (CkN)^{dk/a} \, \beta^{3\alpha+\lambda-5-3k} \, (\lambda_0+1)!\prod_{i=1}^k (\lambda_i)!,
\end{align*}
where in the second inequality we used the trivial bound~\eqref{trivial_norm_bound} to replace $\mu_{\alpha-1}$ by the larger $\mu_{j_i}$, then applied the induction hypothesis, and finally rename $8Cc_A^{a/d}$ to $C$. To produce a norm bound on \eqref{multicommutator_derivative}, the combinatorial factors can be simplified to 
\[\binom{\lambda}{\lambda_0,\ldots,\lambda_k} (\lambda_0+1)!\prod_{i=1}^k (\lambda_i)!=\lambda!(\lambda_0+1)\leq\lambda! N,\] 
which is independent of the specific weak composition of $\lambda$. By the `stars and bars' argument, there are $\binom{\lambda + k}k \leq N^k$ weak compositions of $\lambda$ in \eqref{multicommutator_derivative}. Here, we have used $\lambda +k < N$ and the general bound
\begin{align}
    \binom{n}{k} &\le \frac{n!}{(n-k)!} \le n^k. \label{eq:binom_bound}    
\end{align}
Combining these bounds yields
\[
\|\partial^\lambda \ad_{A_{j_k}}\cdots\ad_{A_{j_1}}(\dot A_{j_0}) \|_{\mu_{\alpha}+\delta} \leq c_A \, (CkN)^{dk/a}N^{k+1} \, \lambda! \,  \beta^{3\alpha+\lambda-3k-5}
\]
which is independent of the choice of $(k+1)$-tuple $(j_0,\ldots, j_k)$.

To produce the final desired bound on $\partial^\lambda Q_\alpha$, note that for fixed $k$, the stars and bars argument gives that there are $\binom{\alpha - 2}{k}< N^k$ compositions of $\alpha-1$ with positive  $(j_0,\ldots, j_k)\in \bbN^{k+1}$. Therefore, recalling that $\beta=c_\beta N^{p_1}$, these bounds combine to show
\begin{align*}
\|\partial^\lambda Q_\alpha\|_{\mu_\alpha+\delta} & \leq c_A \, \lambda!N \, \beta^{3\alpha+\lambda-5}\sum_{k=0}^{\alpha-2}\frac{1}{(k+1)!}\left(\frac{C^{d/a}}{c_\beta^3}N^{2(1+d/a)-3p_1}\right)^k \\
& \leq c_A \, \lambda!N \, \beta^{3\alpha+\lambda-5}\sum_{k=0}^{\alpha-2}\left(\frac{C^{d/a}}{c_\beta^3}\right)^k,
\end{align*}
where we use that $p_1 \geq 2(d/a)+2$ to obtain the second inequality. Picking $c_\beta$ large enough (and independently of $N$) ensures that $\frac{C^{d/a}}{c_\beta^3}\leq 1/2,$ and hence the sum over $k$ is smaller than $2$. As a consequence,
\begin{equation}
    \norm{\partial^\lambda Q_\alpha}_{\mu_\alpha+\delta}\leq 2c_A  \lambda! \, N \, \beta^{3\alpha + \lambda - 5}
    \leq \frac{c_A}{2} \, \lambda! N \, \beta^{3\alpha + \lambda - 4}, \label{eq:Q_estimate}
\end{equation}
where we used $\beta\geq 4$, which can be obtained by increasing $c_\beta$ if necessary.

Estimating the $\mu_\alpha + \delta$ norm of $\partial^\lambda L_\alpha$,
\[
 \|\partial^\lambda L_\alpha\|_{\mu_\alpha+\delta}\leq \sum_{k=2}^\alpha\frac{1}{k!}\sum_{j_1+\dots+j_k=\alpha}\|\partial^\lambda \ad_{A_{j_k}}\cdots\ad_{A_{j_1}}(H)\|_{\mu_\alpha+\delta},
\]
is a very similar exercise. The derivative of order $\lambda_0$ now acts on $H$, the Hamiltonian associated with $\Phi$, whose norm can be estimated by $C_H \, \lambda_0! \, (2/\rho)^{\lambda_0}$, see~\eqref{eq:Hderiv}. The factors of $\beta$ obtained by the induction hypothesis now add up to $3\alpha+(\lambda-\lambda_0)-3k$ and again by choosing $c_\beta$ large enough one has
\begin{equation*}
    (2/\rho)^{\lambda_0} \, \beta^{3\alpha+\lambda-\lambda_0-3k}
    \leq \beta^{3\alpha+\lambda-3k}.
\end{equation*}
The product of all combinatorial factors resulting from a fixed choice of $k$, can be bounded using \eqref{eq:binom_bound} twice to give
\begin{equation*}
    \binom{\lambda + k}{k}\binom{\alpha-1}{k-1}\binom{\lambda}{\lambda_0,\ldots,\lambda_k}\prod_{i=0}^k\lambda_i!
    \le N^{2k-1} \, \lambda!.
\end{equation*}
Incorporating the coefficient $(CkN)^{dk/a}$ obtained from the multicommutator by Lemma~\ref{lem:comm}, we conclude that the terms at fixed $k$ in $L_\alpha$ contribute
\begin{equation}\label{eq:Lalpha}
    \sum_{j_1+\dots+j_k=\alpha} \norm{\partial^\lambda \ad_{A_{j_k}} \cdots \ad_{A_{j_1}}(H)}_{\mu_\alpha+\delta}
    \leq c_A \, \lambda! \, \beta^{3\alpha +\lambda -4} \, \frac{C_H \beta^4}{N} \, \left(\frac{C^{d/a}N^{2(1+d/a)}}{\beta^3}\right)^k.
\end{equation}
As before, so long as $c_\beta$ is sufficiently large, the term in the parenthesis is smaller than $1/2$ and so summing over all $k\geq 2$ gives
\begin{align*}
   \|\partial^\lambda L_\alpha\|_{\mu_\alpha+\delta} 
   & \leq   2c_A \, \lambda! \, \beta^{3\alpha +\lambda -4} \,\frac{C_H\beta^4}{N} \left(\frac{C^{d/a} \, N^{2(1+d/a)}}{\beta^3}\right)^2 \\
   &= c_A \, \lambda! \, \beta^{3\alpha+\lambda-4}\bigg(\frac{2 C_HC^{2d/a}}{c_\beta^2}\bigg)N^{3-2(d+1)/b},
\end{align*}
where for the last equality we use $\beta=c_\beta N^{p_1}$ and the definition of $p_1$ in Corollary~\ref{cor:Ipowers}. Since $b<1$ and $d\in\bbN$, one sees that $3-2(d+1)/b<0$. Hence, up to choosing $c_\beta$ sufficiently large, we conclude that for $N\geq 2$,
\begin{align}
    \norm{\partial^\lambda L_\alpha}_{\mu_\alpha+\delta} \leq \frac{c_A}{2} \, \lambda!N \, \beta^{3\alpha + \lambda - 4}. \label{eq:L_estimate}  
\end{align}
We note that we picked $c_\beta$ large enough a finite number of times and that, given our value of $p_1$, these choices could be made independent of $N$ and the finite volume $\Lambda$. Adding up \eqref{eq:Q_estimate} and \eqref{eq:L_estimate} yields \eqref{eq:dM}, which concludes the proof.
\end{proof}

\section{Proof of the main theorem}\label{sec:proof}

With these estimates in hand, we can now prove the main theorem and so we fix $\epsilon>0$. Since at each step $\alpha-1\to\alpha$ the norm estimates from Proposition~\ref{prop:MainTech} increase by a factor $\beta^3$, the natural parameter in our estimates will be
\begin{equation}\label{eq:theta}
    \theta = \epsilon\beta^3.
\end{equation}
As we will see in \eqref{eq:last eq} below, the optimum choice of the truncation order $N=N(\epsilon)$ will be
\begin{equation}
    N(\epsilon) = \left\lfloor (4c_\beta^3\epsilon)^{-1/(3p_1)}\right\rfloor. \label{eq:optimal_order}
\end{equation}
Thus, any operators that depend on $N$ are, in fact, now functions of $\epsilon$. With this choice, $N^{3p_1}\leq (4c_\beta^3\epsilon)^{-1}$ and hence, recalling the definition~\eqref{eq:def beta} of $\beta$,
\begin{align}
    \theta\leq \frac 14. \label{eq:assump_theta}
\end{align}

To begin, recall the operator $S_{N-1}$ and the remainder $R_{N-1}$ introduced in Section~\ref{subsec:dressing}, see \eqref{eq:UnSn}, \eqref{eq:defRtilde} and \eqref{R_n}. By combining Proposition~\ref{prop:MainTech} with $\nu = 0, 1$ and the trivial bound~\eqref{trivial_norm_bound}, we immediately get that
\begin{equation}\label{eq:S}
    \Vert S_{N-1}\Vert_{1/2} \leq \frac{c_A}{\beta^{3}} \sum_{\alpha=1}^\infty \theta^\alpha\leq \frac{4c_A\theta }{3\beta^3} \quad\text{and}\quad
    \Vert \dot S_{N-1}\Vert_{1/2} \leq \frac{4c_A\theta }{3\beta^2}.
\end{equation}
The main goal now will be to determine a sufficient decay norm bound on $R_{N-1}$ which will be achieved through first bounding
\[\tilde R_{N-1}=-\epsilon (r_1+r_2)-(r_3+r_4) .\]

The terms $r_1$ and $r_3$ from \eqref{eq:rho1}-\eqref{eq:rho3} are averages of operators of the form $[0,1]\ni\lambda\mapsto \ep{-\iu\lambda S_n} \, Y \, \ep{\iu\lambda S_n}$ with respect to positive measures of total mass bounded by one. In each case, the operator $Y$ is a multicommutator of interactions. The terms $r_2$ and $r_4$ from \eqref{eq:rho2}-\eqref{eq:rho4} are finite sums of similar multicommutators. We claim that $\Vert Y\Vert_{1/4}\leq C (2\theta)^N$ in all four cases, a result that follows from Lemma~\ref{lem:comm} and Proposition~\ref{prop:MainTech}. By standard Lieb-Robinson techniques, see for example~\cite[Section~2]{Trotter}, \cite[Example 5.5]{NSY}, conjugating by $\ep{-\iu\lambda S_{N-1}}$ with $\lambda\in[0,1]$ in the definition of $r_1$ and $r_3$ yields in an additional loss of decay for $\tilde R_{N-1}$, and in turn for $R_{N-1} = \ep{\iu S_{N-1}}\tilde R_{N-1}\ep{-\iu S_{N-1}}$, resulting in
\begin{equation}\label{eq:Rn_final_estimate}
    \Vert R_{N-1}\Vert_{1/8}\leq C (2\theta)^N
\end{equation}
for an appropriately chosen $C$. We recall that we may redefine the constant $C$ at each step in our bounds. This will always be done at most a finite number of times, and in a way that is independent of $N$ (and, hence, of $\epsilon$) and the finite volume $\Lambda$ of the system. It is left to prove the desired local bounds on the $Y$'s.

Considering first the term $-\epsilon r_1$ in \eqref{eq:rho1}, one has $Y_1= \epsilon  (-\iu \, \ad_{S_{N-1}})^{N-2}(\dot S_{N-1})$. Applying Lemma~\ref{lem:comm} with a decay loss of $1/4$ along with \eqref{eq:S} produces the decay norm bound 
\begin{equation*}
    \norm{Y_1}_{1/4}\le C \epsilon \left(\frac{(C(N-2))^{d/a}\theta}{\beta^3}\right)^{N-2} \frac{\theta }{\beta^2}\leq C  \theta^N
\end{equation*}
where, again, up to potentially increasing the value of $c_\beta$, this follows since $\beta^3\geq (CN)^{d/a}$ as $3p_1\geq d/a$.

For $\epsilon r_2$ from \eqref{eq:rho2}, we have
\begin{equation}\label{Y_2}
Y_2 = \epsilon\sum_{k=0}^{N-3}\frac{(-\iu)^k}{(k+1)!}\sum_{\substack{1\le j_i\le N-1\\ j_0+\dots+j_k\ge N-1}}\epsilon^{j_0+\dots+j_k} \, \ad_{A_{j_k}}\cdots\ad_{A_{j_1}}(\dot A_{j_0}).
\end{equation}
We rewrite the internal sum as $\sum_{m\geq N-1}\sum_{j_0+\cdots+j_k = m}$ where each $j_i\in\bbN$. As before, there are $\binom{m-1}{k}$ terms in the innermost sum. Combining all factors of $\epsilon$ in \eqref{Y_2}, the sum of the $k$-fold multicommutator at fixed $m$ can be estimated using Lemma~\ref{lem:comm}, Proposition~\ref{prop:MainTech} and~\eqref{trivial_norm_bound}. This results in
\begin{align*}
    \sum_{j_0+\cdots+j_k = m}\epsilon^{m+1} \, \|\ad_{A_{j_k}}\cdots\ad_{A_{j_1}}(\dot A_{j_0})\|_{1/4} & \leq \sum_{j_0+\cdots+j_k = m}\epsilon^{m+1} \left(Ck\right)^{dk/a}\|\dot A_{j_0}\|_{\mu_{j_0}}\prod_{i=1}^k\|A_{j_i}\|_{\mu_{j_i}} \\
    & \leq \frac{C}{\beta^{5}} \left(\frac{Ck^{d/a}}{\beta^3}\right)^k \binom{m-1}{k}\theta^{m+1}.
\end{align*}
Using \eqref{eq:assump_theta} and bounding the binomial coefficient by $2^{m-1}$ gives $\sum_{m\geq N-1}\binom{m-1}{k}\theta^{m+1}\leq (2\theta)^N$. Combining these bounds and increasing $c_\beta$ (if necessary) produces the final estimate,
\begin{equation}\label{Y_2 bound}
    \norm{Y_2}_{1/4}\le \frac{C}{\beta^{5}} \sum_{k\geq 0}\frac{1}{(k+1)!}\left(\frac{CN^{d/a}}{\beta^3}\right)^k (2\theta)^N \leq C(2\theta)^N.
\end{equation}

For $- r_3$ in \eqref{eq:rho3}, we have $Y_3 = (-\iu \, \ad_{S_{N-1}})^{N}(H)$. This can be bounded similarly to $r_1$, but with two more commutators, no derivatives and no prefactor $\epsilon$. Collectively, these small changes amount to the same bound.

Finally, $r_4$ in~\eqref{eq:rho4} can be bounded in the same manner as $r_2$, with
\begin{align*}
Y_4 = \sum_{k=1}^{N-1}\frac{(-\iu)^k}{k!}\sum_{\substack{1\le j_i\le N-1\\ j_1+\dots+j_k\ge N}}\epsilon^{j_1+\dots+j_k} \, \ad_{A_{j_k}}\cdots\ad_{A_{j_1}}(H).
\end{align*}
Compared to $r_2$, the norm of $H$ is estimated as in \eqref{eq:Hderiv} and the sum over $j$'s starts at $N$ rather than $N-1$, and the bound similarly holds.

With this, \eqref{eq:Rn_final_estimate} holds and we can finally compare the Schr\"odinger evolved wavefunction with the dressed ground state. Let $U_\epsilon(s,r)$ be the Schr\"odinger propagator in slow time, and let $V_\epsilon(s,r)$ be the unique solution of 
\begin{equation*}
    \iu\epsilon  \dot V_\epsilon(s,r) = (H_s + R_{N-1}(s)) \, V_\epsilon(s,r)
\end{equation*}
with $V_\epsilon(r,r) = \mathbbm{1}$. Fix $\psi_0\in\operatorname{Ran}\Pi_{N-1}(0)$ and define 
\begin{equation*}
  \psi_\epsilon(s) = U_\epsilon(s,0) \, \psi_0,\qquad  \varphi_\epsilon(s) = V_\epsilon(s,0) \, \psi_0.
\end{equation*}
Then $ \varphi_\epsilon(s)\in\operatorname{Ran}\Pi_{N-1}(s)$ since  $V_\epsilon(s,0) \, \Pi_{N-1}(0) \, V_\epsilon(s,0)^*$ and $\Pi_{N-1}(s)$ solve~\eqref{IVP} with the same initial value $\Pi_{N-1}(0)$. 

Now, fix an observable $O\in \caA_X$ for a finite $X$. We interpolate between the dynamics and obtain
\begin{align*}
    \langle\psi_\epsilon (s) ,O \psi_\epsilon (s)\rangle - \langle\varphi_\epsilon (s) ,O \varphi_\epsilon (s)\rangle &= -\int_0^s \frac{d}{dr} \langle U_\epsilon (s,r) V_\epsilon (r,0) \psi_0, \, O \, U_\epsilon (s,r) V_\epsilon (r,0) \psi_0\rangle \, dr\\
    &=-\frac{\iu}{\epsilon}\int_0^s\left\langle\varphi_\epsilon (r) ,\left[R_{N-1}(r) , U_\epsilon(s,r)^* \, O \, U_\epsilon(s,r)\right] \varphi_\epsilon (r)\right\rangle dr.
\end{align*}
Using~\eqref{eq:Rn_final_estimate} and~\eqref{eq:S}, the commutator is bounded by
\begin{equation}\label{eq:LR}
   \Vert \, [R_{N-1}(r) , U_\epsilon(s,r)^* \, O \, U_\epsilon(s,r)] \, \Vert
   \leq C \, \vert X\vert^2 \left(1+\frac{s-r}{\epsilon}\right)^{d}\Vert O\Vert \,  (2\theta)^N.
\end{equation}
Indeed, since $O$ is localized in $X$, the Lieb-Robinson bound yields that $ U_\epsilon(s,r)^* O U_\epsilon(s,r)$ is almost localized in the $\frac{v(s-r)}{\epsilon}$ fattening of $X$. The commutator of such an observable with the local interaction $R_{N-1}(r)$ is then bounded in operator norm by the product of interaction norm~\eqref{eq:Rn_final_estimate} of $R_{N-1}(r)$, the operator norm of the observable and the volume of its support, see~\cite[Section~2]{Trotter}, \cite[Lemma 5.10, Examples 5.4-5.5]{NSY} for details. Integrating \eqref{eq:LR} over $r$ and using $s\leq 1$ we find
\begin{equation*}
    \frac{1}{\epsilon}\int_0^s\left(1+\frac{s-r}{\epsilon}\right)^{d}dr=\int_0^{s/\epsilon}(1+u)^{d}\, du\leq \left(\frac{2}{\epsilon}\right)^{d+1}
\end{equation*}
from which we conclude
\begin{equation*}
    \left\vert \langle\psi_\epsilon (s) ,O \psi_\epsilon (s)\rangle - \langle\varphi_\epsilon (s),O \varphi_\epsilon (s)\rangle\right\vert 
    \leq C \vert X\vert^2 \, \Vert O\Vert  \, \epsilon^{-(d+1)}  \, (2\theta)^N.
\end{equation*}

By the choice \eqref{eq:optimal_order} of $N$, we have $N \geq (4c_\beta^3 \epsilon)^{-1/(3p_1)}-1$ and applying \eqref{eq:assump_theta} gives
\begin{equation}\label{eq:last eq}
    \epsilon^{-(d+1)} \, (2\theta)^N \leq \epsilon^{-(d+1)} \, 2^{-N}
    \leq 2 \, \epsilon^{-(d+1)} \, 2^{-(4c_\beta^3 \epsilon)^{-1/(3p_1)}}
    \leq C  \ep{-c\epsilon^{-1/(3p_1)}},
\end{equation}
where we absorbed the polynomial factor in the constant $c$. This holds for all $a<b<1$, with 
\begin{equation*}
    p_1 = \frac{d+1}{b} + \frac{2d}{a}.
\end{equation*}
Given $\xi<\frac{1}{9d+3}$, we choose $a<b<1$ such that $\frac{1}{3p_1}\geq\xi$, so that $\ep{-c\epsilon^{-1/(3p_1)}}\leq \ep{-c\epsilon^{-\xi}}$ for $\epsilon\leq 1$, which is the claim of the theorem.\qed

\section{Technical lemmas}\label{sec:garage}

\subsection{Two complex lemmas}

For completeness, we present two results from complex analysis, which are used to carry out the analytical argument in Section~\ref{sec:analyticity}. Let $\Omega\subset\bbC$ be a domain and denote by $H(\Omega)$ the set of holomorphic functions on $\Omega$.
\begin{lem}\label{lem:twoconst}
Let $\Omega$ be a bounded Jordan domain whose boundary is the union of two arcs $E$ and $F$. Suppose that $f\in H(\Omega)\cap C(\overline\Omega)$ takes values in a Banach space. Assume that $\norm f\le m$ on $E$ and $\norm f\le M$ on $F$, with $0< m, M$. Then
\begin{equation*}
   \norm{f(z)}\le m^{\omega(z)}M^{1-\omega(z)}
\end{equation*}
for all $z\in\Omega$, where $\omega$ is the harmonic measure of $E$ relative to $\Omega$.
\end{lem}
\noindent Recall that the harmonic measure of $E$ relative to $\Omega$ is the solution of the Dirichlet problem in $\Omega$ with boundary data equal to the indicator function of $E\subset\partial\Omega$.
\begin{proof}
The function $u(z)=\log\norm{f(z)}=\sup_{\norm\ell\le1}\log|\ell(f(z))|$ is subharmonic, as a supremum of subharmonic functions. Then $v = u-\omega\log m-(1-\omega)\log M$ is subharmonic, bounded above, and by assumption
\begin{equation*}
    v(z)\leq 0\quad\text{for all }z\in\partial\Omega\setminus\{e_1,e_2\}
\end{equation*}
where $e_1,e_2$ are the endpoints of $E$. The claim then follows from the maximum principle.
\end{proof}

We will use the bound on a semi-circle, on which the harmonic measure can be computed by a conformal transformation. The bound stated here on the upper half-disc holds similarly on the lower half-disc.
\begin{lem}\label{lem:hm}
Let $D^+=\{|z|<1:\operatorname{Im}(z)>0\}$, $E=(-1,1)$, and $F = \partial D^+\cap \{\operatorname{Im}(z) > 0\}$. The harmonic measure of $E$ relative to $D^+$ is 
\begin{equation*}
   \omega(z)=1-\tfrac2\pi\arg \left(\frac{1+z}{1-z}\right) .
\end{equation*}
In particular, for all $z\in D^+ $ with $\vert z\vert = \frac{1}{2}$,
\begin{equation}\label{eq:Bound on HM}
    \omega(z)> 1-\tfrac2\pi\arctan\sqrt 3 = \frac13.
\end{equation}
\end{lem}
\begin{proof}
The M\"obius map $w=(1+z)/(1-z)$ sends $D^+$ to the first quadrant, $E$ to the positive real axis and $F$ to the positive imaginary axis, and the map $\zeta=w^2$ then sends the quadrant to the upper half plane. The harmonic measure of the positive real axis relative to the upper half plane is $1-\arg(\zeta)/\pi$, hence $\omega(z)=1-\tfrac2\pi\arg w(z)$. 

Letting $z=r\ep{\iu \varphi}$,
\begin{equation*}
     w=\frac{(1+z)(1-\bar z)}{|1-z|^2}=\frac{1-r^2+2\iu r\sin\varphi}{|1-z|^2},
\end{equation*}
so $\tan\arg w=2r\sin\varphi/(1-r^2)$. When $r=\tfrac12$ this equals $\frac43\sin\varphi\le\frac43<\sqrt 3$, which yields~\eqref{eq:Bound on HM} for all $z\in D^+$ with $|z|=\tfrac12$.
\end{proof}

\subsection{Locality estimates for multicommutators}

Before proving the locality bound on multicommutators, we recall the standard but quantitative bound on the domination of polynomials by exponentials, which has been used repeatedly in this work.

\begin{lem}\label{lem:abs}
For $p\in\mathbb{N}$, $\delta\in(0,1]$, $b\in(0,1]$, and $r\ge0$,
\begin{equation*}
    (1+r)^p\le\kappa_p^{(b)}(\delta) \, \ep{\delta r^b},\quad \text{where }\kappa_p^{(b)}(\delta)=\Big(\frac{2 p}{b\delta}\Big)^{ p/b}.
\end{equation*}
\end{lem}
\begin{proof}
If $r\le1$, then since $2p/(b\delta)\ge 2$
\[
(1+r)^p\le2^p\leq 2^{p/b} \leq \left(\frac{2p}{b\delta}\right)^{p/b} \ep{\delta r^b}.
\]
If $r>1$, then $(1+r)^p\le2^pr^p$. Maximizing $r^p\ep{-\delta r^b}$ over $r$ yields $(p/(b\delta))^{p/b}\ep{-p/b}$. Then $2^p\le2^{p/b}$ gives
\begin{align}
  (1+r)^p\ep{-\delta r^b}\le2^p\left(\frac{p}{b\delta}\right)^{p/b} &\le\left(\frac{2p}{b\delta}\right)^{p/b}. \qedhere  
\end{align}
\end{proof}

Given two interactions $F$ and $G$, we define the commutator interaction by
\[
\iu [F,G](Z)=\sum_{\substack{X\cup Y=Z \\ X\cap Y\neq\emptyset}}\iu [F(X),G(Y)],
\]
for any finite $Z\subset \Gamma$. The sum is over a finite collection of pairs $(X,Y)$, and the result is hermitian, hence defines a bona fide interaction. The following produces decay estimates for commutators of interactions.

\begin{lem}\label{lem:comm} Let $0<\mu'-\mu\le1$. If $F,G$ are two interactions, then
\begin{equation*}
     \norm{[F,G]}_{\mu}\le 4 c_\Gamma \, \kappa_d^{(a)}(\mu'-\mu) \norm F_{\mu'}\norm G_{\mu'} .
\end{equation*}
Moreover, for interactions $F_1,\dots,F_k,G$,
\begin{equation*}
 \norm{\ad_{F_k}\cdots\ad_{F_1}(G)}_\mu
 \le \Big(\frac{Ck}{\mu'-\mu}\Big)^{dk/a}\norm G_{\mu'}\prod_{i=1}^k\norm{F_i}_{\mu'},
\end{equation*}
where $C=(4c_\Gamma)^{a/d}\, 2d/a$.
\end{lem}
\begin{proof}
By subadditivity~\eqref{eq:subadd},
\begin{equation*}
    \sum_{Z\ni x}\ep{\mu D(Z)}\norm{[F,G](Z)}\le2\sum_{\substack{X\cap Y\neq\emptyset\\ x\in X\cup Y}}\ep{\mu D(X)}\norm{F(X)}\ep{\mu D(Y)}\norm{G(Y)}.
\end{equation*}
We first consider the case $x\in X$. Then there is $y\in Y$ such that $y\in X$, and so the above is bounded by
\begin{equation*}
    2\sum_{X\ni x} \ep{\mu D(X)}\norm{F(X)} \sum_{y\in X} \sum_{Y\ni y} \ep{\mu D(Y)} \norm{G(Y)} \le 2 \norm G_{\mu }\sum_{X\ni x}|X| \, \ep{\mu D(X)}\norm{F(X)}.
\end{equation*}
By Lemma~\ref{lem:abs}, $|X|\le c_\Gamma(1+\diam(X))^d \le c_\Gamma \, \kappa_d^{(a)}(\mu'-\mu) \, \ep{(\mu' -\mu)D(X)}$. This, and the same argument for the case $x\in Y$ yields the first claim.

For the multicommutator, we apply the single-commutator bound $k$ times with decay loss $(\mu'-\mu)/k$ at each step, and then use the trivial bound to insert $\|F_i\|_{\mu'}$. The result follows from $4 c_\Gamma \kappa_d^{(a)}(\delta)=(C/\delta)^{d/a}$.
\end{proof}

\bigskip
\bigskip

\noindent \textbf{Acknowledgements.} SB and AY gratefully acknowledge the support and hospitality of the Isaac Newton Institute (INI) at the University of Cambridge during the programme \textit{Mathematics of many-body entanglement} held from 1 September 2026 to 18 December 2026, during which AY was supported by a Heilbronn Fellowship. SB is supported by NSERC of Canada under Grant RGPIN-2024-03927. AY is supported in part by the National Science Foundation under grant DMS-2607091 as well as the Simons Foundation under grant SFI-MPS-TSM-00025204. MM gratefully acknowledges the possibility for the research visit with SB as part of the VIRS programme at UBC in 2019 as well as financial support from the UBC, the University of Tübingen (which was MM's affiliation at the time), and the German Academic Exchange Service (DAAD) under grant 57438025 (PKZ: 91719838).

\medskip

\noindent\textbf{Use of AI.} While most of the work that led to this publication predates the use of AI, Claude Opus 5.5 was instrumental in the development of the analyticity argument of Section~\ref{sec:analyticity}. It was further used to proofread the final version of the draft.

\bibliographystyle{unsrt}
\bibliography{refs}

@article{BMNS,
  title         = {Automorphic Equivalence within Gapped Phases of Quantum Lattice Systems},
  author        = {Bachmann, S. and Michalakis, S. and Nachtergaele, B. and Sims, R.},
  journal       = {Communications in Mathematical Physics},
  volume        = {309},
  number        = {3},
  pages         = {835--871},
  year          = {2012},
  publisher     = {Springer},
  doi           = {10.1007/s00220-011-1380-0},
  eprint        = {1102.0842},
  archivePrefix = {arXiv},
  primaryClass  = {math-ph}
}

@article{BDF,
  author    = {Bachmann, S. and De Roeck, W. and Fraas, M.},
  title     = {The Adiabatic Theorem and Linear Response Theory for Extended Quantum Systems},
  journal   = {Communications in Mathematical Physics},
  year      = {2018},
  volume    = {361},
  number    = {3},
  pages     = {997--1027},
  doi       = {10.1007/s00220-018-3117-9},
  url       = {https://doi.org/10.1007/s00220-018-3117-9}
}

@article{BDFPRL,
  author    = {Bachmann, S. and De Roeck, W. and Fraas, M.},
  title     = {Adiabatic Theorem for Quantum Spin Systems},
  journal   = {Physical Review Letters},
  volume    = {119},
  issue     = {6},
  pages     = {060201},
  numpages  = {6},
  year      = {2017},
  publisher = {American Physical Society},
  doi       = {10.1103/PhysRevLett.119.060201},
  url       = {https://link.aps.org/doi/10.1103/PhysRevLett.119.060201}
}

@article{YinLucas,
  title = {Prethermalization and the Local Robustness of Gapped Systems},
  author = {Yin, C. and Lucas, A.},
  journal = {Physical Review Letters},
  volume = {131},
  issue = {5},
  pages = {050402},
  numpages = {6},
  year = {2023},
  publisher = {American Physical Society},
  doi = {10.1103/PhysRevLett.131.050402},
  url = {https://link.aps.org/doi/10.1103/PhysRevLett.131.050402}
}

@article{Gallone,
  author = {Gallone, M.},
  title = {On Exponentially Long Prethermalization Timescales in Isolated Quantum Systems},
  journal = {Studies in Applied Mathematics},
  volume = {157},
  number = {3},
  year = {2026},
  eprint = {2604.13781},
  archivePrefix = {arXiv},
  primaryClass = {math-ph},
  doi = {10.48550/arXiv.2604.13781}
}

@article{Nenciu1993,
  author    = {Nenciu, G.},
  title     = {{Linear adiabatic theory. Exponential estimates}},
  journal   = {Communications in Mathematical Physics},
  volume    = {152},
  number    = {3},
  pages     = {479--496},
  year      = {1993},
  doi       = {10.1007/BF02096616},
  url       = {https://doi.org}
}

@article{Garrido,
  author  = {Garrido, L.M.},
  title   = {Generalized Adiabatic Invariance},
  journal = {Journal of Mathematical Physics},
  volume  = {5},
  number  = {3},
  pages   = {355--362},
  year    = {1964},
  doi     = {10.1063/1.1704127},
  url     = {https://doi.org/10.1063/1.1704127}
}

@article{BerryQPC,
  author  = {Berry, M.V.},
  title   = {Quantum phase corrections from adiabatic iteration},
  journal = {Proceedings of the Royal Society of London. A. Mathematical and Physical Sciences},
  volume  = {414},
  pages   = {31--46},
  year    = {1987},
  doi     = {10.1098/rspa.1987.0131}
}

@article{JoyePfister,
  author  = {Joye, A. and Pfister, C.-E.},
  title   = {Exponentially small adiabatic invariant for the {S}chr{\"o}dinger equation},
  journal = {Communications in Mathematical Physics},
  year    = {1991},
  volume  = {140},
  number  = {1},
  pages   = {15--41},
  doi     = {10.1007/BF02099288}
}

@article{HagedornJoye,
  title     = {Elementary Exponential Error Estimates for the Adiabatic Approximation},
  author    = {Hagedorn, G.A. and Joye, A.},
  journal   = {Journal of Mathematical Analysis and Applications},
  volume    = {267},
  number    = {1},
  pages     = {235--246},
  year      = {2002},
  publisher = {Elsevier},
  doi       = {10.1006/jmaa.2001.7765}
}

@article{ADH,
  author    = {Abanin, D. and De Roeck, W. and Huveneers, F.},
  title     = {Exponentially Slow Heating in Periodically Driven Many-Body Systems},
  journal   = {Physical Review Letters},
  volume    = {115},
  number    = {25},
  pages     = {256803},
  year      = {2015},
  publisher = {American Physical Society},
  doi       = {10.1103/PhysRevLett.115.256803},
  url       = {https://link.aps.org/doi/10.1103/PhysRevLett.115.256803},
  archivePrefix = {arXiv},
  eprint    = {1507.01474},
  primaryClass  = {cond-mat.stat-mech}
}

@article{ADHH,
  author    = {Abanin, D. and De Roeck, W. and Ho, W.W. and Huveneers, F.},
  title     = {A Rigorous Theory of Many-Body Prethermalization for Periodically Driven and Closed Quantum Systems},
  journal   = {Communications in Mathematical Physics},
  volume    = {354},
  number    = {3},
  pages     = {809--827},
  year      = {2017},
  doi       = {10.1007/s00220-017-2930-x},
  eprint    = {1509.05386},
  archivePrefix = {arXiv},
  primaryClass  = {math-ph}
}

@article{DemirplakRice,
  author  = {Demirplak, M. and Rice, S.A.},
  title   = {Adiabatic Population Transfer with Control Fields},
  journal = {The Journal of Physical Chemistry A},
  volume  = {107},
  number  = {46},
  pages   = {9937--9945},
  year    = {2003},
  doi     = {10.1021/jp030708a}
}

@article{Berry,
  title     = {Transitionless quantum driving},
  author    = {Berry, M.V.},
  journal   = {Journal of Physics A: Mathematical and Theoretical},
  volume    = {42},
  number    = {36},
  pages     = {365303},
  year      = {2009},
  publisher = {IOP Publishing},
  doi       = {10.1088/1751-8113/42/36/365303},
  url       = {https://iopscience.iop.org/article/10.1088/1751-8113/42/36/365303}
}

@article{GueryOdelin,
  author = {Gu\'ery-Odelin, D. and Ruschhaupt, A. and Kiely, A. and Torrontegui, E. and Mart\'{\i}nez-Garaot, S. and Muga, J. G.},
  title = {Shortcuts to adiabaticity: Concepts, methods, and applications},
  journal = {Reviews of Modern Physics},
  volume = {91},
  number = {4},
  pages = {045001},
  year = {2019},
  publisher = {American Physical Society},
  doi = {10.1103/RevModPhys.91.045001},
  url = {https://link.aps.org/doi/10.1103/RevModPhys.91.045001},
  eprint = {1904.08448},
  archivePrefix = {arXiv},
  primaryClass = {quant-ph}
}

@article{Kato,
  author    = {Kato, T.},
  title     = {On the Adiabatic Theorem of Quantum Mechanics},
  journal   = {Journal of the Physical Society of Japan},
  year      = {1950},
  volume    = {5},
  number    = {6},
  pages     = {435--439},
  doi       = {10.1143/JPSJ.5.435},
  url       = {https://doi.org/10.1143/JPSJ.5.435},
  publisher = {Physical Society of Japan}
}

@article{HastingsLSM,
  title = {{L}ieb-{S}chultz-{M}attis in higher dimensions},
  author = {Hastings, M.B.},
  journal = {Physical Review B},
  volume = {69},
  issue = {10},
  pages = {104431},
  numpages = {14},
  year = {2004},
  publisher = {American Physical Society},
  doi = {10.1103/PhysRevB.69.104431},
  url = {https://link.aps.org/doi/10.1103/PhysRevB.69.104431}
}

@article{HastingsWen,
  author    = {Hastings, M.B. and Wen, X.-G.},
  title     = {Quasiadiabatic continuation of quantum states: The stability of topological ground-state degeneracy and emergent gauge invariance},
  journal   = {Physical Review B},
  volume    = {72},
  issue     = {4},
  pages     = {045141},
  numpages  = {15},
  year      = {2005},
  publisher = {American Physical Society},
  doi       = {10.1103/PhysRevB.72.045141},
  url       = {https://link.aps.org/doi/10.1103/PhysRevB.72.045141}
}

@article{SchriefferWolff,
  author = {Schrieffer, J.R. and Wolff, P.A.},
  title = {{Relation between the Anderson and Kondo Hamiltonians}},
  journal = {Physical Review},
  volume = {149},
  issue = {2},
  pages = {491--492},
  numpages = {0},
  year = {1966},
  publisher = {American Physical Society},
  doi = {10.1103/PhysRev.149.491},
  url = {https://link.aps.org/doi/10.1103/PhysRev.149.491}
}

@article{BravyiSF,
  title     = {{Schrieffer-Wolff transformation for quantum many-body systems}},
  author    = {Bravyi, S. and DiVincenzo, D.P. and Loss, D.},
  journal   = {Annals of Physics},
  volume    = {326},
  number    = {10},
  pages     = {2793--2826},
  year      = {2011},
  doi       = {10.1016/j.aop.2011.06.004},
  url       = {https://doi.org/10.1016/j.aop.2011.06.004}
}

@article{DattaSF,
  author    = {Datta, N. and Fr{\"o}hlich, J. and Rey-Bellet, L. and Fern{\'a}ndez, R.},
  title     = {{Low-temperature phase diagrams of quantum lattice systems. II. Convergent perturbation expansions and stability in systems with infinite degeneracy}},
  journal   = {Helvetica Physica Acta},
  volume    = {69},
  number    = {5-6},
  pages     = {752--820},
  year      = {1996}
}

@article{TeufelNEASS,
  author       = {Teufel, S.},
  title        = {Non-equilibrium Almost-Stationary States and Linear Response for Gapped Quantum Systems},
  journal      = {Communications in Mathematical Physics},
  year         = {2020},
  volume       = {373},
  number       = {2},
  pages        = {621--653},
  doi          = {10.1007/s00220-019-03407-6},
  issn         = {1432-0916},
  eprint       = {1708.03581},
  archivePrefix= {arXiv},
  primaryClass = {math-ph}
}

@article{Else,
  author    = {Else, D.V. and Ho, W.W. and Dumitrescu, P.T.},
  title     = {Long-Lived Interacting Phases of Matter Protected by Multiple Time-Translation Symmetries in Quasiperiodically Driven Systems},
  journal   = {Physical Review X},
  volume    = {10},
  issue     = {2},
  pages     = {021032},
  numpages  = {38},
  year      = {2020},
  publisher = {American Physical Society},
  doi       = {10.1103/PhysRevX.10.021032},
  url       = {https://link.aps.org/doi/10.1103/PhysRevX.10.021032}
}

@article{GL,
  author  = {Gallone, M. and Langella, B.},
  title   = {Prethermalization and Conservation Laws in Quasi-Periodically Driven Quantum Systems},
  journal = {Journal of Statistical Physics},
  volume  = {191},
  number  = {8},
  pages   = {100},
  year    = {2024},
  doi     = {10.1007/s10955-024-03313-9},
  url     = {https://doi.org/10.1007/s10955-024-03313-9}
}

@article{Kuwahara,
  title   = {Rigorous Bound on Energy Absorption and Generic Relaxation in Periodically Driven Quantum Systems},
  author  = {Mori, T. and Kuwahara, T. and Saito, K.},
  journal = {Physical Review Letters},
  volume  = {116},
  issue   = {12},
  pages   = {120401},
  numpages = {5},
  year    = {2016},
  publisher = {American Physical Society},
  doi     = {10.1103/PhysRevLett.116.120401},
  url     = {https://link.aps.org/doi/10.1103/PhysRevLett.116.120401},
  eprint  = {1509.03968},
  archivePrefix = {arXiv},
  primaryClass = {cond-mat.stat-mech}
}

@article{MonacoTeufel,
  author  = {Monaco, D. and Teufel, S.},
  title   = {Adiabatic currents for interacting fermions on a lattice},
  journal = {Reviews in Mathematical Physics},
  volume  = {31},
  number  = {03},
  pages   = {1950009},
  year    = {2019},
  doi     = {10.1142/S0129055X19500090},
  eprint  = {1707.01852},
  archivePrefix = {arXiv}
}

@article{LRB1,
  author    = {Lieb, E.H. and Robinson, D.W.},
  title     = {The finite group velocity of quantum spin systems},
  journal   = {Communications in Mathematical Physics},
  year      = {1972},
  volume    = {28},
  number    = {3},
  pages     = {251--257},
  doi       = {10.1007/BF01645779},
  url       = {https://doi.org/10.1007/BF01645779}
}

@article{LRB2,
  author  = {Nachtergaele, B. and Sims, R.},
  title   = {{L}ieb-{R}obinson Bounds and the Exponential Clustering Theorem},
  journal = {Communications in Mathematical Physics},
  volume  = {265},
  number  = {1},
  pages   = {119--130},
  year    = {2006},
  doi     = {10.1007/s00220-006-1556-1},
  eprint  = {math-ph/0506030},
  archivePrefix = {arXiv}
}

@article{SP,
  author  = {Sels, D. and Polkovnikov, A.},
  title   = {Minimizing irreversible losses in quantum systems by local counterdiabatic driving},
  journal = {Proceedings of the National Academy of Sciences},
  volume  = {114},
  number  = {20},
  pages   = {E3909--E3916},
  year    = {2017},
  doi     = {10.1073/pnas.1619826114},
  url     = {https://www.pnas.org/doi/10.1073/pnas.1619826114}
}

@article{Claeys,
  title = {Floquet-Engineering Counterdiabatic Protocols in Quantum Many-Body Systems},
  author = {Claeys, P.W. and Pandey, M. and Sels, D. and Polkovnikov, A.},
  journal = {Physical Review Letters},
  volume = {123},
  issue = {9},
  pages = {090602},
  numpages = {6},
  year = {2019},
  publisher = {American Physical Society},
  doi = {10.1103/PhysRevLett.123.090602},
  url = {https://link.aps.org/doi/10.1103/PhysRevLett.123.090602}
}

@article{NSY,
  title   = {Quasi-Locality Bounds for Quantum Lattice Systems. {I}. {L}ieb-{R}obinson Bounds, Quasi-Local Maps, and Spectral Flow Automorphisms},
  author  = {Nachtergaele, B. and Sims, R. and Young, A.},
  journal = {Journal of Mathematical Physics},
  volume  = {60},
  number  = {6},
  pages   = {061101},
  year    = {2019},
  doi     = {10.1063/1.5095769},
  eprint  = {1810.02428},
  archivePrefix = {arXiv},
  primaryClass  = {math-ph},
  url     = {https://arxiv.org/abs/1810.02428}
}

@phdthesis{Thesis,
  author       = {Maier, Marcel},
  title        = {{BCS} Theory in the Weak Magnetic Field Regime for Systems with Nonzero Flux and Exponential Estimates on the Adiabatic Theorem in Extended Quantum Lattice Systems},
  year         = {2022},
  eprint       = {2210.04746},
  archivePrefix = {arXiv},
  primaryClass = {math-ph},
  doi          = {10.48550/arXiv.2210.04746},
  url          = {https://arxiv.org/abs/2210.04746}
}

@article{Trotter,
  author       = {Bachmann, S. and Lange, M.},
  title        = {Trotter Product Formulae for $*$-Automorphisms of Quantum Lattice Systems},
  journal      = {Annales Henri Poincar{\'e}},
  year         = {2022},
  volume       = {23},
  number       = {12},
  pages        = {4463--4487},
  doi          = {10.1007/s00023-022-01207-8},
  eprint       = {2105.14168},
  archivePrefix = {arXiv},
  primaryClass = {math-ph}
}

\end{document}